\documentclass[nofootinbib, nobibnotes, amsmath, amssymb, aps, prd, preprintnumbers]{revtex4-2}
\usepackage{graphicx}
\usepackage{xcolor}
\usepackage{bm}
\usepackage{physics}
\usepackage{siunitx}
\usepackage{subcaption}
\usepackage{csquotes}
\usepackage{orcidlink}
\usepackage{interval}
\usepackage[labelformat=simple]{subcaption}
\usepackage{tikz}
\usetikzlibrary{arrows.meta,positioning}
\usepackage{hyperref}

\DeclareSIUnit\solarmass{\text{\ensuremath{M_\odot}}}
\DeclareSIUnit\parsec{pc}

\begin{document}
\preprint{ET-1084A-26}

\title{Parametrized isospectral black hole spectroscopy with the Einstein Telescope}

\author{Eve Dones \orcidlink{0009-0003-0239-4584}}
\email{edones@ibs.re.kr}
\affiliation{Cosmology, Gravity, and Astroparticle Physics Group, Center for Theoretical Physics of the Universe, Institute for Basic Science (IBS), Daejeon, 34126, Korea}
\author{Hugo Roussille \orcidlink{0000-0002-8407-1230}}
\email{roussille@thphys.uni-heidelberg.de}
\affiliation{Institute for Theoretical Physics, Heidelberg University, Philosophenweg 16, 69120, Heidelberg, Germany}

\date{\today}

\begin{abstract}
    Black hole spectroscopy is a promising path to test General Relativity (GR) using gravitational-wave observations. These tests can follow three approaches: one can either check the consistency of the measured spectrum with GR, compute and fit QNM spectra predicted by specific modified theories of gravity, or constrain deviations from GR using a parametrized framework. While the first approach is theory-agnostic, it cannot go beyond a null hypothesis test. The latter two allow for constraints on deviations from GR, but generally break isospectrality, introducing independent axial and polar quasi-normal mode spectra and therefore additional frequencies and parameters to constrain. In this work, we propose a variant of the third approach: a theory-agnostic parametrization of deviations from GR that preserves isospectrality in the quasi-normal mode spectrum of slowly rotating black holes, at linear order in spin. This allows us to go beyond consistency tests of GR without introducing additional spectral parameters, and to apply usual black hole spectroscopy techniques to this setup. We compute the spectrum and use a Fisher-matrix analysis to investigate whether deformations can be expected to be measured by the Einstein Telescope. We identify one such deformation that cannot be mimicked by a change of the remnant mass and spin, which can be measured with a single \enquote{golden event} as soon as deviations from General Relativity reach $\simeq \SI{8}{\percent}$, and detected at $3\sigma$ when they reach $\simeq\SI{20}{\percent}$.
    
\end{abstract}

\maketitle

\tableofcontents

\section*{Introduction}

With the increasing sensitivity of current gravitational-wave detectors and the prospects of future observatories, such as the Einstein Telescope and Cosmic Explorer, black hole spectroscopy appears as a promising tool for testing general relativity and alternative theories of gravity during the ringdown phase of compact binary coalescences~\cite{Berti:2025hly,LIGOScientific:2025wao}. During this phase, the gravitational-wave signal can be described as a superposition of damped oscillations, known as quasi-normal modes (QNMs), whose characteristic frequencies and damping times encode information about the remnant black hole and the underlying theory of gravity. These modes can be computed within the framework of black hole perturbation theory (BHPT), which describes the response of a black hole to small perturbations.

While the first black hole solution in GR was obtained by Schwarzschild only a few years after the formulation of this theory~\cite{Schwarzschild1916}, the construction of a framework for the study of perturbations of this solution took forty additional years, up to the seminal work by Regge and Wheeler~\cite{Regge:1957td}.  Indeed, this requires several technical points: defining properly the gauge, the basis of decomposition of the metric perturbations, and working through the algebra that casts ten linearized Einstein equations into decoupled Schrödinger-like equations, which are called respectively Regge-Wheeler and Zerilli equations.

Obtaining rotating black hole solutions in GR is a much harder task than in the static case: the first rotating solution was obtained by Kerr in 1963, nearly fifty years after the formulation of GR~\cite{Kerr:1963ud}. Naturally, the study of perturbations in this context is also much more involved. The Teukolsky equation, describing the decoupled dynamics of two master degrees of freedom on a Kerr metric, was derived in 1972~\cite{Teukolsky:1972my, Teukolsky:1973ha}, making use of the Newman-Penrose formalism, which makes the reconstruction of metric components much more difficult than for the decomposition used by Regge and Wheeler~\cite{Chrzanowski:1975wv,Kegeles:1979an,Green:2019nam}. In particular, the Teukolsky equation has a structure that differs significantly from the one of the Regge-Wheeler and Zerilli equations (at zero spin, it yields the Bardeen-Press equation, which plays an important role in the transformation theory of Schwarzschild perturbations).

For both non-rotating and rotating black holes, axial and polar perturbations display an important property, namely that their spectra are identical: this is \emph{isospectrality}. This property is at the heart of the study of BH perturbations in GR. From the theoretical point of view, it can be shown to stem from a symmetry that relates solutions of one equation to solutions of the other~\cite{Glampedakis:2017rar}. In the static case, this symmetry allows one to write both potentials of the Schrödinger-like equations as superpartners, derived from the same superpotential. In the rotating case, axial and polar perturbations are not separated in the Teukolsky formalism, whose single spectrum describes both parities. Isospectrality appears in the transformation theory of Chandrasekhar and Detweiler~\cite{Chandrasekhar:1976zz}, which maps the Teukolsky equation onto Schrödinger-like equations. It can, however, be recovered as a realization of a supersymmetry between two potentials deriving from a superpotential, within a perturbative framework in the black-hole spin~\cite{Franchini:2023xhd}.

Isospectrality plays a crucial role when performing BH spectroscopy in GR. Indeed, in a GW detector, one does not observe directly purely axial or polar perturbations. Instead, the measured quantity is a combination of both \enquote{plus} and \enquote{cross} polarizations, and each of these polarizations contains a combination of polar and axial modes. More precisely, under the assumption of equatorial symmetry, modes with $\ell + m$ even are taken from the polar spectrum while modes with $\ell+m$ odd are taken from the axial one (see Sec.~4.3.1 of~\cite{Berti:2025hly}). If this assumption is removed, both spectra can contribute for each value of $(\ell, m)$. Therefore, in general, modeling the ringdown requires the input of both axial and polar QNM spectra. However, in GR, these spectra are identical thanks to isospectrality: this implies that only one spectrum is needed to perform BH spectroscopy using both polarizations of GWs, halving the number of parameters required compared to a case where isospectrality would not hold.

In this work, our aim is to propose a theory-agnostic parametrization of deviations of a black hole's quasi-normal mode spectrum that is both (i) realistically measurable by future instruments such as Einstein Telescope and (ii) close to what actual modified theories of gravity might yield, namely small deviations from GR. To this end, following (i), we argue that it is necessary to impose isospectrality. Indeed, if isospectrality is broken, the QNM spectrum separates into axial and polar modes: if equatorial symmetry holds, different modes belong to different (independent) spectra, while if it does not hold each GR mode is split into a doublet containing both axial and polar modes.\footnote{Theories with additional fields, such as Einstein-dilaton-Gauss-Bonnet gravity, can feature additional families of modes, including scalar-led QNMs~\cite{Blazquez-Salcedo:2016enn}. It has recently been argued that the ringdown signal will be contaminated by the QNM frequencies of any new field~\cite{Lestingi:2025jyb,Asuncion:2026efk}, which would add even more freedom but cannot be described by our current analysis.} Furthermore, as deviations from GR are expected to be tiny, axial and polar frequencies would be very close to each other, making them very difficult to resolve given the small number of oscillations measurable in the ringdown~\cite{Silva:2026jih}. In both cases, the number of parameters that describe the ringdown signal is much higher, reducing the observational interest of the parametrization. Finally, maintaining isospectrality is consistent with current observations, which show no evidence of isospectrality breaking~\cite{Chung:2026nwo}, and it is theoretically natural to investigate first the deviations from GR that break as few of its symmetries as possible.

For all these reasons, we will investigate deviations from GR that maintain isospectrality. In the modified theories of gravity studied so far, isospectrality is generically broken, with few exceptions. A recent example finds a unique EFT for which isospectrality holds in the eikonal limit~\cite{Cano:2024wzo} (and the corresponding theory coincides with corrections from type II string theory), and this property was related to a gravitational electric-magnetic duality at the light ring~\cite{Bah:2026aia}. However, these works do not propose a corresponding superpotential. Superpotential deformations that preserve isospectrality have been considered for Schwarzschild black holes~\cite{Cardoso:2019mqo, Zhang:2026vgd}. The path we choose in this work is to parametrize deviations from GR directly at the level of the superpotential without assuming a given theory. This ensures isospectrality of the deformed QNM spectrum while staying as theory-agnostic as possible. We therefore consider the slowly-rotating superpotential given in~\cite{Franchini:2023xhd} and deform it in order to produce isospectral deformations of the QNM spectrum of rotating BHs.

With the family of parametrized isospectral deviations that we obtain, our next goal is to forecast how much of these deviations could be measured by future GW detectors, and in particular the Einstein Telescope (ET). ET is a proposed third-generation GW detector that will greatly increase the detection rate of binary BH mergers, to about \num{e5} per year, out to redshift above 20~\cite{ET:2019dnz,Branchesi:2023mws,ET:2025xjr}. Its geometry and site are still being decided: a triangle with \SI{10}{\kilo\metre} arms, or two L-shaped detectors with \SI{15}{\kilo\metre} arms (2L), at the candidate sites of Sardinia (Italy), Lusatia (Germany) and the Meuse-Rhine region (Belgium, Germany and the Netherlands)~\cite{ETO:GCR2026}. With the other third-generation detectors, ET will be a powerful tool to test GR with BH spectroscopy~\cite{Dreyer:2003bv,Berti:2005ys,Berti:2016lat,Berti:2018vdi,Bhagwat:2023jwv,Maselli:2023khq,Pacilio:2023mvk,Berti:2025hly}. We consider the misaligned-2L configuration: one L in Sardinia and one in the Meuse-Rhine region, the second rotated by~\ang{42.5} with respect to the first. 

In order to perform this forecast, we start by parametrizing the deviations from GR we consider. To this end, to be as generic as possible, we decompose them onto Chebyshev polynomials. This allows us to represent many sufficiently regular functions with only a handful of coefficients~\cite{Grandclement:2007sb}. Our first goal is then to find the combination of coefficients to which BH spectroscopy with ET is the most sensitive (excluding mass and spin shifts of the remnant BH). We do this by computing the Fisher matrix for the ringdown fit and finding its principal directions~\cite{Huterer:2002hy,Raveri:2018wln}, given a well-motivated prior on the Chebyshev coefficients. We call the resulting combination $\Phi$, and we check that it depends only weakly on our assumptions (shape of the prior, orientation of the source). We find that this most sensitive deviation boils down to a bump in the superpotential near the light ring of the BH, as can be expected from~\cite{Volkel:2022khh,Thomopoulos:2025nuf}.

Finally, we perform a \enquote{reduced fit} whose only free parameters are the remnant mass and spin and the deformation $\Phi$. Injecting a GR signal, we find the precision to which $\Phi$ can be measured: this allows us to forecast how many observations would be required to observe a deviation from GR at $3\sigma$. We also confirm the Fisher matrix analysis using a Markov-chain Monte Carlo (MCMC) analysis.

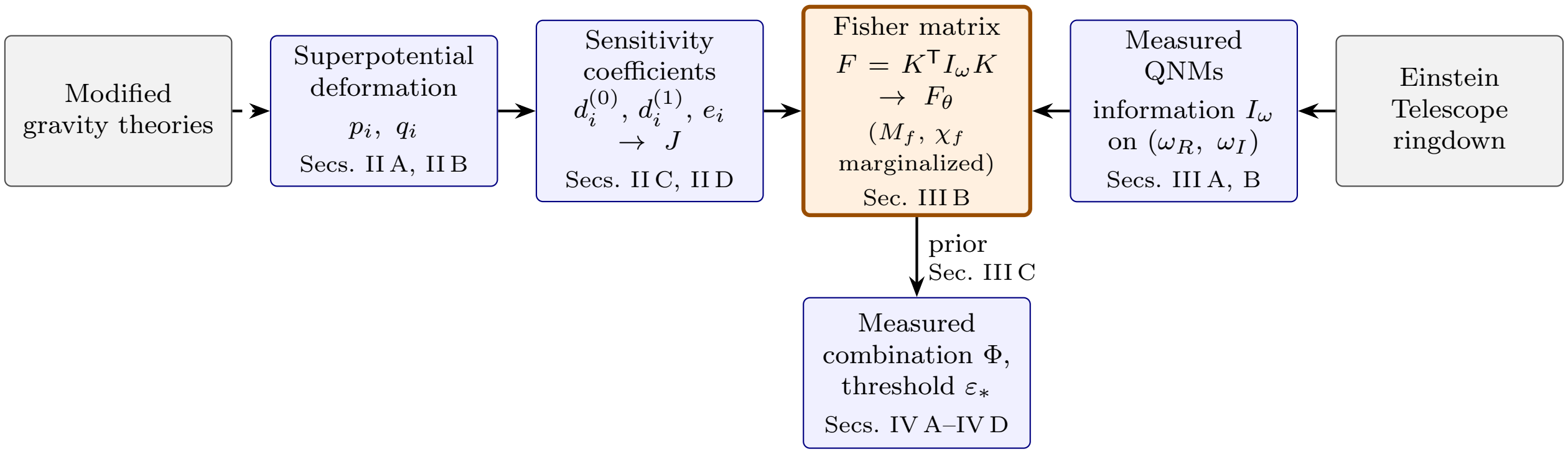
\begin{figure}[!htb]
    \centering
    \begin{tikzpicture}[
        node distance=0.4cm and 0.4cm,
        box/.style={draw, rounded corners=2pt, align=center, text width=2.2cm, minimum height=1.6cm,
            font=\footnotesize, inner sep=3pt, execute at begin node={\hyphenpenalty=10000}},
        ours/.style={box, fill=blue!6, draw=blue!50!black},
        ext/.style={box, fill=gray!10, draw=gray!60!black},
        hub/.style={box, fill=orange!12, draw=orange!60!black, very thick},
        arr/.style={-{Stealth[length=2.2mm]}, thick}
        ]
        \node[ext] (mg) {Modified gravity theories};
        \node[ours, right=of mg] (sp) {Superpotential deformation\\[2pt] $p_i,\ q_i$\\[2pt] {\scriptsize Secs.~\ref{sec:modeling-deformations},~\ref{sec:chebyshev-series}}};
        \node[ours, right=of sp] (sens) {Sensitivity coefficients\\[2pt] $d^{(0)}_i,\, d^{(1)}_i,\, e_i$\\ $\to J$\\[2pt] {\scriptsize Secs.~\ref{sec:QNM-computation},~\ref{sec:sensitivity-coeffs}}};
        \node[hub, right=of sens] (fis) {Fisher matrix\\[2pt] $F=K^{\mathsf T} I_\omega K$\\ $\to F_\theta$\\[1pt] {\scriptsize ($M_f$, $\chi_f$ marginalized)}\\[1pt] {\scriptsize Sec.~\ref{sec:fisher-summary}}};
        \node[ours, below=0.85cm of fis] (res) {Measured combination $\Phi$, threshold $\varepsilon_*$\\[2pt] {\scriptsize Secs.~\ref{sec:fisher-results}--\ref{sec:stacking}}};
        \node[ours, right=of fis] (qnm) {Measured QNMs\\[2pt] information $I_\omega$ on $(\omega_R,\ \omega_I)$\\[2pt] {\scriptsize Secs.~\ref{sec:ringdown-model},~\ref{app:fisher}}};
        \node[ext, right=of qnm] (et) {Einstein Telescope ringdown};
        \draw[arr, dashed] (mg) -- (sp);
        \draw[arr] (sp) -- (sens);
        \draw[arr] (sens) -- (fis);
        \draw[arr] (et) -- (qnm);
        \draw[arr] (qnm) -- (fis);
        \draw[arr] (fis) -- node[right, font=\footnotesize, align=left] {prior\\[-1pt] {\scriptsize Sec.~\ref{sec:prior-chebyshev}}} (res);
    \end{tikzpicture}
    \caption{Schematic structure of our work. From the theory side, we propose a parametrization of modified gravity theories through a deformation of the superpotential. This maintains isospectrality, which is crucial for observations. We compute the sensitivity coefficients, which encode how the QNM spectrum depends on these deformations. From the data side, we forecast how precisely the Einstein Telescope measures the complex QNM frequencies of a golden event. Using the Fisher matrix of the deformation coefficients, marginalized over the remnant mass and spin, along with a prior on these coefficients, we identify the one combination of deformations $\Phi$ that a single event can measure.}
    \label{fig:framework}
\end{figure}

In Sec.~\ref{sec:superpotential}, we start with the presentation of the formal framework behind isospectrality and the definition of the slowly rotating superpotential. In Sec.~\ref{sec:QNM-spectrum}, we decompose the superpotential deviations in Chebyshev polynomials and obtain the deformed QNM spectrum as a function of the polynomial coefficients. Then, in Secs.~\ref{sec:ET-forecast} and~\ref{sec:ET-results}, we describe the setup we consider for the ET forecast: first, an analysis of the Fisher matrix of the complete fit in order to find its most sensitive direction, then a reduced fit with flat priors. A schematic description of our work is given in Fig.~\ref{fig:framework}.

\section{Superpotential in GR}
\label{sec:superpotential}

In this section, we describe the theoretical framework for the perturbations of a rotating BH, focusing in particular on the property of isospectrality. We first consider the static case of a Schwarzschild BH, where the relation between odd- and even-parity perturbations is explicit. We then discuss how this structure extends to a rotating Kerr BH through a low-spin expansion, following the results of~\cite{Franchini:2023xhd}.

\subsection{Schwarzschild case}
\label{sec:Schwarzschild-superpotential}

\begin{figure}[!htb]
    \centering
    \includegraphics{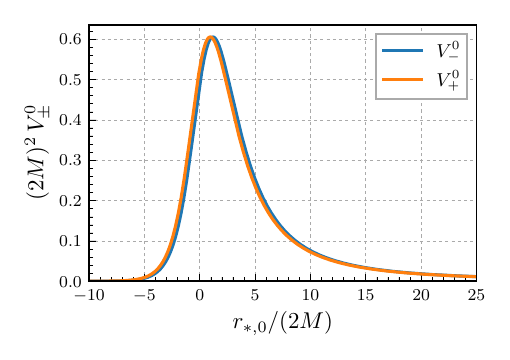}
    \caption{Potentials $V^0_+$ and $V^0_-$ for $\ell = 2$.}
    \label{fig:potentials}
\end{figure}

Let us consider a Schwarzschild BH in spherical coordinates:
\begin{equation}
    \dd{s}^2 = - f_0 \dd{t}^2 + \frac{\dd{r}^2}{f_0} + r^2 \big(\dd{\theta}^2 + \sin^2\theta \dd{\varphi}^2 \big) \,,
\end{equation}
with $f_0(r) = 1 - \flatfrac{2 M}{r}$. Spherical symmetry of the background allows one to decompose perturbations onto spherical harmonics. In Fourier space, the dynamics of each $(\ell, m)$ mode is described by the Regge-Wheeler and Zerilli equations~\cite{Regge:1957td, Zerilli:1970se}:
\begin{equation}\label{RWZ_eqs}
    \dv[2]{\psi_\pm}{r_{*,0}} + \big(\omega^2 - V^0_\pm\big) \psi_\pm = 0 \,,
\end{equation}
where we dropped the $(\ell, m)$ indices in the wave functions $\psi_\pm$ for simplicity. The tortoise coordinate is defined by $\dd{r} = f_0 \dd{r_{*,0}}$, and the odd- and even-parity potentials are given by
\begin{subequations}
    \begin{align}
        V^0_- &= f_0 \Big[\frac{\ell(\ell+1)}{r^2} - \frac{6M}{r^3}\Big] \,,\label{eq:RW-potential}\\
        V^0_+ &= \frac{f_0}{r^3} \frac{72M^3 + 6\lambda^2 M r^2 + \lambda^2(\lambda+2)r^3 + 36M^2 \lambda r}{(6M+\lambda r)^2} \,,
    \end{align}
\end{subequations}
where $\lambda = \ell(\ell + 1) - 2$. These potentials are shown in Fig.~\ref{fig:potentials}.
As mentioned before, the two potentials $V^0_\pm$ are superpartners~\cite{Cooper:1994eh} and can therefore be derived from a common superpotential $W_0$. From now on, we use units $2M=1$, so that the horizon is located at $r=1$ and $f_0=1-1/r$. Following~\cite{Franchini:2023xhd}, we express the potentials as \footnote{The usual form of superpartner potentials, $V^0_\pm=\mathcal W^2\pm\dv*{\mathcal W}{r_{*,0}}-\kappa_0^2/36$, is recovered with $\mathcal W=3W_0+\kappa_0/6$.}
\begin{equation}
    V^0_\pm = 9W_0^2 \pm 3\dv{W_0}{r_{*,0}} + \kappa_0 W_0 \,,
    \label{eq:superpotential-schwarzschild}
\end{equation}
where $\kappa_0=\lambda(\lambda+2)$ and 
\begin{equation}
    W_0 = \frac{f_0}{r(3+\lambda r)} \,.
\end{equation}
This property was obtained initially by Chandrasekhar in~\cite{Chandrasekhar:1975nkd,Chandrasekhar:1975zza}. It gives rise to a complete transformation theory of the perturbations of a Schwarzschild BH~\cite{Chandrasekhar1983,Glampedakis:2017rar}, that allows one to cast solutions of the Regge-Wheeler equation into solutions of the Zerilli equation and vice-versa.  It is the reason for the isospectrality of even and odd parity perturbations of a Schwarzschild BH and is linked to the algebraically special modes~\cite{Chandrasekhar:1984mgh, Berti:2009kk}. As we discuss below, it turns out that this can be generalized to the case of rotating black holes, although only through a low-spin expansion.

\subsection{Extension to slowly-rotating Kerr}
\label{sec:slowly-rotating-superpotential}

In~\cite{Franchini:2023xhd}, the author considered the first-order perturbation of the Kerr metric in the slow-rotation limit, and derived the corrections to the Regge-Wheeler and Zerilli equations up to second order in the spin $a$. He showed that the two associated potentials $V_\pm$ remain superpartners, as in the non-rotating case, provided a particular choice of the tortoise coordinate is made. Then, axial and polar equations take the same form as in~\eqref{RWZ_eqs}, and the associated potentials can be generated by a superpotential $W$ as
\begin{equation}
    V_\pm=\beta_0^2W^2+\beta_0\frac{\mathrm dW}{\mathrm d r_*}+\kappa_0W+\kappa_0\kappa\,.
    \label{eq:superpotential-rotating}
\end{equation}
Both the superpotential $W$ and the tortoise coordinate now admit expansions in powers of $a$.
The latter is defined by
\begin{equation}
    \dd{r_*} =\frac{\dd{r}}{f_T} \,.
\end{equation}
In this work, we will only consider corrections at leading order in spin. We therefore define
\begin{equation} 
    f_T=f_0\Bigl( 1+\frac{iam}{\rho}f_1  \Bigr)+\mathcal{O}\big[(a m)^2\big] \,,
\end{equation}
along with
\begin{equation}
    W = W_{0} + \frac{iam}{\rho}W_{1} + \mathcal{O}\big[(a m)^2\big]\,, \qquad W_{1}=\tilde{W}_{1} + \rho^2\bar{W}_{1} \,.
    \label{eq:superpotential-decomposition}
\end{equation}
In~\eqref{eq:superpotential-rotating}, we have introduced $\beta_0=\pm 3$ for the polar and axial sector, respectively, so that the Schwarzschild expression ~\eqref{eq:superpotential-schwarzschild} is recovered in the zero-spin limit. The horizon remains at $r=1$ at first order in spin. We also use $\rho = -i \omega$ and $\kappa = \frac{2}{9} i a m \rho  \lambda +\mathcal{O}\big[(a m)^2\big]$. For a structure like~\eqref{eq:superpotential-rotating} to exist in the rotating case, the building blocks entering the tortoise coordinate must take the form~\cite{Franchini:2023xhd}
\begin{align} 
    f_0&=1-\frac{1}{r}\,, \\
    f_1&=-\frac{ \lambda^2(\lambda+2)(\lambda+10)r^4 +6\lambda(7\lambda+10)r^3 -3\lambda(\lambda-24)r^2 +144r-36 }{ 6(\lambda+2)r^4(\lambda r+3)^2 }\,. 
\end{align}
The corresponding building blocks of the superpotential are then given by\footnote{In Eq.~(62) of~\cite{Franchini:2023xhd}, the integration constant $\bar\kappa_1=-\bar k_1$ is misprinted as $2/9$ instead of $2\lambda/9$.}~\cite{Franchini:2023xhd}
\begin{subequations}
    \begin{align}
        &W_{0}=\frac{f_0}{r(3+\lambda r)}\,,\\
        &\bar{W}_{1}= -\frac{
            2\lambda^3(\lambda+2)r^4
            +12\lambda^2(\lambda+2)r^3
            +3\lambda(7\lambda+10)r^2
            +18\lambda r+9
        }{
            9(\lambda+2)r^2(\lambda r+3)^2
        }\,,\\
        &\tilde{W}_{1}=-\frac{(r-1)\left[
            \lambda^2(2\lambda+1)(\lambda+10)r^4
            +\lambda(4\lambda^2+115\lambda+30)r^3
            +6\lambda(\lambda+42)r^2
            +36(\lambda+7)r+36
            \right]}{
            6(\lambda+2)r^6(\lambda r+3)^3
        }\,.
    \end{align}
\end{subequations}

\section{Deformed quasi-normal mode spectrum}
\label{sec:QNM-spectrum}

In this section, we consider possible deformations of the superpotentials and study their effects on the QNM spectrum. We first discuss the modifications that can be introduced and identify the structures and properties that should be preserved. Then, we propose a natural parametrization providing a systematic and flexible framework to describe deviations from the original superpotential. We finally present the numerical method used to compute the shifts in the QNM frequencies.

\subsection{Modeling physical deformations}
\label{sec:modeling-deformations}

Let us investigate how to parametrize deviations from the GR superpotential. In previous work, parametrized deviations were directly encoded at the level of the scattering potentials $V_+$ and $V_-$. This approach was first developed in the seminal work on the \enquote{Parametrized black hole quasinormal ringdown}~\cite{Cardoso:2019mqo}, and later applied to slowly rotating Kerr black holes~\cite{Hatsuda:2020egs} and generalized to rotating black holes~\cite{Cano:2024jkd,Yu:2025wpb}. It was recently used to constrain deviations with GW250114~\cite{Volkel:2026qqz}. In this work, since we introduce deviations in the superpotential itself, both potentials $V_-$ and $V_+$ will be modified while staying superpartners. We can therefore consider only the simpler of the two, namely the axial potential $V_-$.

Several questions arise when one wants to propose such deviations: as they will modify the Schrödinger equation~\eqref{RWZ_eqs}, they might change the boundary conditions on the wave function $\psi_-$. Furthermore, these deformations can in general depend on all quantities that label perturbations, namely $(M, a, \ell, m)$, plus any other deformation parameters. Choosing a well-motivated perturbation ansatz requires selecting which of these parameters are actually relevant to label deformations.

In the present work, we will first impose that boundary conditions be unchanged with respect to GR. More precisely, we do not want the deformations to impact the shape of the potential $V_-$ at the horizon and spatial infinity. At infinity, we require the leading $r^{-2}$ tail of the potential, which contains the centrifugal term, to be that of GR. At the horizon, we require the deformation not to change the value of the potential, since a modified near-horizon behavior is usually plagued with issues in the asymptotic behavior of perturbations~\cite{Langlois:2022eta}. Note that at first order in spin, the GR potential itself does not vanish at the horizon (see Sec.~\ref{sec:QNM-computation}). In practice, boundary conditions are set by the behavior of the components of $W$ at the horizon and infinity: $W_0$ and $\tilde{W}_1$ vanish at both points, while $\bar{W}_1$ does not (it tends to $-2\lambda/9$ at infinity). Therefore, we will parametrize deviations by multiplying $W_0$ and $\tilde{W}_1$ by arbitrary factors, which does not change their asymptotic behaviors, while keeping $\bar{W}_1$ as in GR.

Following this prescription, we define the modified superpotential via
\begin{align}
    &W_{\text{mod}}=W_{0,\text{mod}}+\frac{iam}{\rho}W_{1,\text{mod}} +\mathcal{O}\big[(a m)^2\big]\,,\\
    &W_{0,\text{mod}}=W_{0}[1+h_0(r)]\,,\\
    &W_{1,\text{mod}}=\tilde{W}_{1}\Bigl[1+h_1(r)\Bigr]+\rho^2\bar{W}_{1}\,,
\end{align}
where $h_0$ and $h_1$ are two arbitrary functions controlling the deviations in respectively the non-rotating and the first-order-in-spin contributions. The original superpotential $W$ is recovered if these deformation functions are set to zero. 

In general, the functions $h_0$ and $h_1$ may depend on $(M, a, \ell, m)$. First, at linear order in spin, $a$ enters the perturbation equations only through the combination $am$, which already appears explicitly in~\eqref{eq:superpotential-decomposition}. The functions $h_0$ and $h_1$ multiply the terms of order zero and one in $am$, so that they depend neither on $a$ nor on $m$ at this order. Then, $h_0$ and $h_1$ are dimensionless. In units of the remnant mass, they can depend on $M$ only through the ratio of a coupling length of the theory to $M$, which is a constant for a single event (see Sec.~\ref{sec:stacking} for several events).

Our only hypothesis is then that $h_0$ and $h_1$ are independent of $\ell$, corresponding to purely radial deformations of the superpotentials acting the same way on all multipoles. Consequently, the angular dependence of the deformed potentials is entirely inherited from the $\ell$-dependent GR superpotential building blocks $W_0$, $\bar W_1$ and $\tilde W_1$. This differs from the parametrized QNM framework, in which the deformation coefficients of the potential may explicitly depend on $\ell$~\cite{Cardoso:2019mqo,McManus:2019ulj}. Allowing such a dependence here would require an independent set of coefficients for each measured multipole, which would significantly increase the number of parameters, similar to a violation of isospectrality.

\subsection{Decomposition into Chebyshev series}
\label{sec:chebyshev-series}

We now turn to the parametrization of the functions $h_0$ and $h_1$ themselves. As explained earlier, in this work, we wish to consider deformations that are as general as possible in order to account for future developments. To this end, we choose to decompose the functions $h_0$ and $h_1$ onto Chebyshev polynomials: as we will explain below, this spectral decomposition of functions is very general and allows one to represent many typical functions with only a few coefficients.

\begin{figure}[!htb]
    \centering
    \begin{subfigure}{0.48\textwidth}
        \centering
        \includegraphics{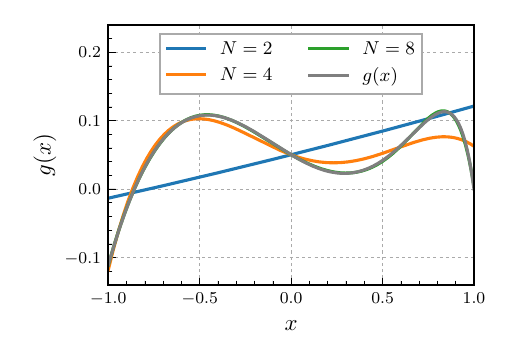}
        \caption{Interpolants of $g$ for various values of $N$.}
        \label{fig:chebychev-decomposition:approximants}
    \end{subfigure}
    \hfill
    \begin{subfigure}{0.48\textwidth}
        \centering
        \includegraphics{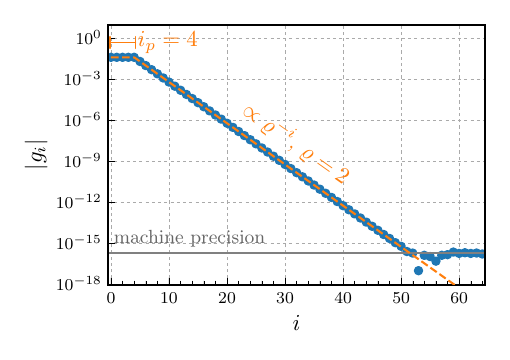}
        \caption{Coefficients $g_i$ of the Chebyshev decomposition.}
        \label{fig:chebychev-decomposition:coefficients}
    \end{subfigure}
    \caption{Chebyshev decomposition of the function $g$, analytic on $\interval{-1}{1}$, defined by $g(x) = x^3/2 + x^2/4 + 1/4 - 1/(5-4x)$. \subref{fig:chebychev-decomposition:approximants} The interpolants $I_N\!g$ for increasing $N$. We see that $N=8$ is already sufficient to nearly reproduce the behavior of $g$. \subref{fig:chebychev-decomposition:coefficients} The decrease of the coefficients $g_i$ with $i$: they are constant up to $i_p=4$, then decay as $\varrho^{-i}$ with $\varrho=2$, as given by~\eqref{eq:varrho-singularity}, until they reach machine precision.}
    \label{fig:chebychev-decomposition}
\end{figure}

The main idea behind Chebyshev spectral decomposition is to represent any sufficiently regular function $g$ as an infinite sum of Chebyshev polynomials:
\begin{equation}
    g(x) = \sum_{i=0}^{+\infty} g_i T_i(x) \,,\qquad x \in \interval{-1}{1} \,,
    \label{eq:chebyshev-decomposition}
\end{equation}
where $T_n$ denotes the Chebyshev polynomial of the first kind of order $n$. One of the main advantages of spectral methods is that, for smooth enough functions, the convergence of the right-hand-side sum in~\eqref{eq:chebyshev-decomposition} is very fast. Concretely, one defines the interpolant $I_N\!g$ of a function $g$ by
\begin{equation}
    I_N g = \sum_{i=0}^{N} \tilde g_i T_i(x) \,,\qquad I_N g(x_k) = g(x_k)\,,\qquad x_k=\cos\frac{(2k+1)\pi}{2N+2}\,,\ k=0,\dots,N\,.
\end{equation}
This describes the polynomial of degree $N$ that coincides with $g$ at the $N+1$ Chebyshev points (and the $\tilde g_i$ coincide with the $g_i$ in the limit $N \to +\infty$). Then, the approximation error $\norm{g - I_N\!g}$ converges to zero faster than any power of $N$~\cite{Grandclement:2007sb}. For a function analytic on $\interval{-1}{1}$, as in the example below, the convergence is even geometric: $\norm{g-I_N\!g}\propto\varrho^{-N}$. In Fig.~\ref{fig:chebychev-decomposition}, we show an example of this very fast convergence by plotting the interpolants of a function $g$ defined by
\begin{equation}
    g(x) = \frac{x^3}{2} + \frac{x^2}{4} + \frac14 - \frac{1}{5-4x} \,.
    \label{eq:example-f}
\end{equation}
We see that $N = 8$ is already nearly indistinguishable from $g$. Convergence can be better understood through the study of the coefficients $g_i$: we see that they have the same magnitude up to some index $i_p$ (a \enquote{plateau}), after which they decay geometrically\footnote{Here, the function $g$ is chosen such that this behavior is very explicit. In general, oscillations around this simple behavior can be seen, depending on the exact shape of the function considered.}: $|g_i|\propto\varrho^{-i}=e^{-i\ln\varrho}$. We call $i_p$ the end of the plateau and $\varrho$ the decay rate. The value of $\varrho$ is controlled by the singularity structure of the function $g$, while $i_p$ is controlled by both the strength of the singularity and the regular part of the function. Consider a function with a singularity at $x = x_s$, with $|x_s| > 1$. Then
\begin{equation}
    \varrho = |x_s| + \sqrt{x_s^2-1} \,.
    \label{eq:varrho-singularity}
\end{equation}
In the case of the example~\eqref{eq:example-f}, this yields $\varrho = 2$, as seen in Fig.~\ref{fig:chebychev-decomposition}.

Our goal will then be to use the Chebyshev decomposition to represent deformations to the superpotential. If the deformation has no singularity closer to the exterior than those of the GR superpotential itself (e.g.\ $W_0$ has a pole at $r=-3/\lambda$, which gives $\varrho\simeq7$ for $\ell=2$), its coefficients decay fast and a few of them represent it accurately.

Following this reasoning, we parametrize the deviation functions $h_0$ and $h_1$ in the following way:
\begin{subequations}\label{eq:deviation_functions}
    \begin{align}
        h_0(r) &= \sum^{N_{\text{max}}}_{i=0}p_i T_i\bigl(1-\frac{2}{r}\bigr) \,,\\
        h_1(r) &= \sum^{M_{\text{max}}}_{i=0}q_i T_i\bigl(1-\frac{2}{r}\bigr) \,,
    \end{align}
    \label{eq:decomposition-h0-h1}
\end{subequations}
where we have introduced two integers $M_\text{max}$ and $N_\text{max}$. Since $T_i(1)=1$ for all $i$, the factor $1+h_0$ tends to $1+\sum_ip_i$ at infinity, which would change the coefficient of the $r^{-2}$ tail of the potential, and likewise $1+\sum_iq_i$ for the leading tail of the spin term. To keep these tails as in GR, we impose
\begin{equation}
    \sum^{N_{\text{max}}}_{i=0}p_i=\sum^{M_{\text{max}}}_{i=0}q_i=0 \,.
    \label{eq:zero-sum}
\end{equation}
The deformation functions then vanish at infinity, while they take the generally nonzero values $\sum_i(-1)^ip_i$ and $\sum_i(-1)^iq_i$ at the horizon. Since $W_0$ and $\tilde W_1$ vanish there, this does not change the potential at the horizon. With a few terms, this parametrization accurately represents any deformation whose singularities lie far from the exterior region. Given the reasoning of Sec.~\ref{sec:modeling-deformations}, the coefficients $p_i$ and $q_i$ do not depend on $M$, $a$, $\ell$ nor $m$. They constitute the set of modified gravity parameters, and our goal will now be to compute the evolution of the QNM spectrum as a function of this set of parameters.

\subsection{Numerical computation of QNM spectrum}
\label{sec:QNM-computation}

Given a Schrödinger-like equation~\eqref{RWZ_eqs}, computing the QNM spectrum amounts to solving the eigenvalue problem for the differential operator $-\dv*[2]{}{r_*} + V_\pm$ along with physical boundary conditions at infinity ($r_* \to \infty$) and the horizon ($r_* \to -\infty$), namely that perturbations be outgoing in the former case and ingoing in the latter. In the slowly-rotating limit, we do not solve the Regge-Wheeler equation~\eqref{RWZ_eqs} since it is limited to static BHs. Instead, we solve the Schrödinger-like equation for the potential $V_-$ that derives from the slowly-rotating superpotential~\eqref{eq:superpotential-decomposition}. The expression of $V_-$ is\footnote{As argued by Franchini in~\cite{Franchini:2023xhd}, this potential is linked by a Darboux transformation to the ones obtained by Chandrasekhar and Detweiler~\cite{Chandrasekhar:1976zz}.}
\begin{equation}
    V_- = V^0_- + \frac{iam}{\rho}\left(U+\rho^2 S\right)+\mathcal{O}\big[(a m)^2\big] \,,
    \label{eq:deformed-potential}
\end{equation}
where $V^0_- = 9W_0^2 - 3f_0\,\dv*{W_0}{r} + \kappa_0 W_0$ is the Regge-Wheeler potential~\eqref{eq:superpotential-schwarzschild} and we defined
\begin{subequations}
    \begin{align}
        U&=18\,W_0\tilde W_1 + \kappa_0\tilde W_1 - 3f_0\Big(\dv{\tilde W_1}{r} + f_1\dv{W_0}{r}\Big)\,,\\
        S&=18\,W_0\bar W_1 + \kappa_0\bar W_1 - 3f_0\dv{\bar W_1}{r} + \frac{2\lambda\kappa_0}{9}\,.
    \end{align}
\end{subequations}
The deformed potential is obtained by replacing $W_0\to W_0(1+h_0)$ and $\tilde W_1\to\tilde W_1(1+h_1)$ in these expressions.

Since the formulation of BH perturbations into a Schrödinger-like problem, several numerical methods have been developed to perform QNM computations. The main difficulty is that the choice of physical boundary conditions means the differential operator is not self-adjoint~\cite{Nollert:1999ji, Berti:2009kk}. This implies that traditional methods for eigenvalue computation might not hold. Semi-analytical methods based on the WKB approximation have been proposed~\cite{Schutz:1985km, Iyer:1986np, Konoplya:2003ii}. The most naive method, which consists in a shooting method from the horizon and infinity coupled with a matching procedure, was the first one used to compute QNMs numerically~\cite{Chandrasekhar:1975zza}. One of the most accurate numerical methods is the one proposed by Leaver~\cite{Leaver:1985ax}, which relies on a mathematical result by Gautschi concerning the convergence of series whose coefficients are defined by recursion relations~\cite{Gautschi1967}. This is the one we use in this project.

Integrating $\mathrm{d}r_* =\mathrm{d}r/f_T$ to the first order in spin, the tortoise coordinate reads
\begin{equation}
    r_* =r + \mathrm{ln}(r-1) - \frac{iam}{\rho}\Delta(r)
\end{equation}
with 
\begin{equation}
    \Delta(r) = \!\begin{aligned}[t]&
        \frac{\lambda(4\lambda^2+21\lambda+30)}
        {9(\lambda+2)(\lambda+3)}
        \ln(\lambda r+3)
        -\frac{5\lambda^2-36}{18(\lambda+2)}\ln r
        -\frac{\lambda^2+7\lambda+18}{6(\lambda+3)}
        \ln(r-1)\\
        & +\frac{\lambda^2}{9(\lambda+2)(\lambda r+3)}
        -\frac{2(2\lambda+9)}{9(\lambda+2)r}
        +\frac{1}{3(\lambda+2)r^2}
        +\text{const} \,.\end{aligned}
\end{equation}
In particular, the logarithms simplify in the function $\Delta(r)$ at spatial infinity. Hence, the tortoise coordinate has the asymptotic behavior 
\begin{subequations}
    \begin{align}
        r_* &\xrightarrow{ r \rightarrow 1 } \ln(r-1)\bigl(1+  \frac{i a m }{\rho}\frac{\lambda^2+7\lambda+18}{6(\lambda+3)}\bigr) \,, \\
        r_* & \xrightarrow{ r \rightarrow +\infty } r +  \ln(r)\,.
    \end{align}
\end{subequations}
As for the axial potential $V_-$, it vanishes at spatial infinity, and at the horizon $V_{-,\text{mod}}(r\rightarrow 1) = -ia m \rho\frac{\lambda (\lambda+1)}{3(\lambda+3)}  +\mathcal{O}\big[(a m)^2\big]$. At both boundaries, the function $\psi_-$ behaves like
\begin{equation}
    \psi_- \sim A e^{-\sqrt{\rho^2 + V_{-}} r_*} + B e^{\sqrt{\rho^2 + V_{-}} r_*}\,,
\end{equation}
Since QNMs must be outgoing at spatial infinity, and ingoing at the horizon, we have 
\begin{subequations}
    \begin{align}
        &\psi_- \sim  A (r-1)^{-i(\omega-am)} \qquad \text{when} \;r_*\rightarrow -\infty\,, \\ 
        &\psi_- \sim  B e^{i\omega r}r^{i\omega} \qquad \qquad \quad \; \text{when} \;r_*\rightarrow \infty\,,
    \end{align}
\end{subequations}
An appropriate ansatz for $\psi_-$ is then 
\begin{equation}\label{ansatz}
    \psi_- = e^{i \omega r}r^{i \omega}\bigl(1-\frac{1}{r}\bigr)^{-i(\omega-am)}\mathcal F(r)\,,
\end{equation}
where $\mathcal F$ is an arbitrary function that is expanded in powers of $1-1/r$ as
\begin{equation}
    \mathcal F(r)=\sum_{n=0}^{+\infty} u_n \bigl(1-\frac{1}{r}\bigr)^n\,.
\end{equation}
By injecting~\eqref{ansatz} into the wave equation~\eqref{RWZ_eqs} with the potential~\eqref{eq:deformed-potential}, we find that the coefficients $u_n$ are linked via a recursion relation involving $P= \mathrm{max}(2 \, N_{\text{max}}, N_{\text{max}}+ M_{\text{max}})+11$ terms of the form 
\begin{equation}
    \sum_{p=-1}^{P-2}c_p(n) u_{n-p}=0\,.
\end{equation}
where $c_p(n)=0$ for $n<p $. 
It is possible to reduce this recursion relation to a three-term one using a Gaussian reduction procedure. The idea is to eliminate the last coefficient $c_{P-2}(n)$ by redefining the other coefficients as $c'_{-1}(n)=c_{-1}(n)$ and for $p\ge 0$
\begin{equation}
    \begin{cases}
        c'_p(n)= c_p(n), & \text{for } 0\leq n\leq P-3,\\[6pt]
        c'_p(n)= c_p(n)-\dfrac{c'_{p-1}(n-1)}{c'_{P-3}(n-1)}c_{P-2}(n), & \text{for } n\geq P-2.
    \end{cases}
\end{equation}
This procedure is iterated $P-3$ times until the initial recursion relation can be recast into 
\begin{equation}
    \left\{
    \begin{aligned}
        &A_0 u_1 + B_0 u_0 = 0 \,,\\
        &A_n u_{n+1} + B_n u_n + C_n u_{n-1} = 0 \quad \text{for} \; n\geq 1\,.
    \end{aligned}
    \right.
\end{equation}
Following Leaver~\cite{Leaver:1985ax}, the QNMs are computed numerically by finding the roots of the continued fraction function $F$ defined by 
\begin{align}\label{eq:continued_fraction_function}
    F(\omega) = B_0 - \frac{A_0 C_1}{B_1 - \frac{A_1 C_2}{B_2 - \dots }} \,.
\end{align}
In practice, in order to evaluate $F$, we truncate the continued fraction to some depth $N_{\rm cf}$ and check that the resulting spectrum is independent of $N_{\rm cf}$.

\begin{figure}[!htb]
    \centering
    \includegraphics{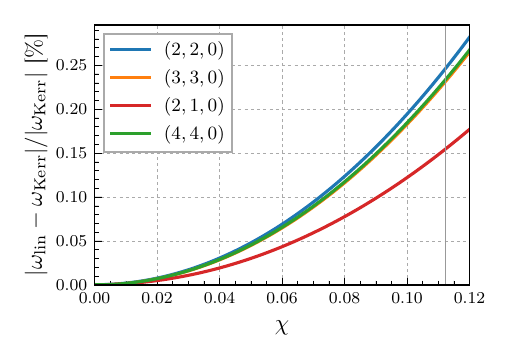}
    \caption{Relative difference between the GR quasi-normal modes at first order in spin and the exact Kerr ones, for the four modes of Sec.~\ref{sec:ringdown-model}, as a function of the dimensionless spin $\chi$. The vertical line marks the remnant spin $\chi_f=0.112$ of the golden event.}
    \label{fig:slow-vs-kerr}
\end{figure}

In GR, the modes obtained in this way at first order in spin differ from the exact Kerr ones by at most \SI{0.25}{\percent} for $\chi\le0.112$, the spin of the event considered in Sec.~\ref{sec:ET-forecast}, as shown in Fig.~\ref{fig:slow-vs-kerr}. The difference grows as $\chi^2$, as expected from the neglected terms.

\subsection{Sensitivity coefficients}
\label{sec:sensitivity-coeffs}

The response of QNM frequencies to small deformations of the potential is the object of the parametrized QNM framework~\cite{Cardoso:2019mqo,McManus:2019ulj}, which was applied to slowly rotating Kerr black holes~\cite{Hatsuda:2020egs} and extended to modified Teukolsky equations~\cite{Cano:2024jkd,Yu:2025wpb} and to overtones~\cite{Hirano:2024fgp}. Spectral shifts beyond Kerr can also be computed perturbatively from the Teukolsky formalism~\cite{Hussain:2022ins}, and the ringdown of phenomenologically modified black holes was studied in~\cite{Thomopoulos:2025nuf}.

We consider the vector of modified gravity parameters
\begin{equation}
    \bm{\theta} = \left(p_0, p_1, \dots, p_{N_\text{max}}, q_0, q_1, \dots, q_{M_\text{max}} \right) \,,
\end{equation}
where the coefficients $p_i$ and $q_i$ are those of the deviation functions~\eqref{eq:deviation_functions}. With this in hand, we want to understand how the QNM spectrum computed with Leaver's method depends on $\bm{\theta}$. We are interested in small deviations from GR, which implies that the coefficients $\theta_i$ of $\bm{\theta}$ will be small. Therefore, instead of computing numerically the modes for sampled values of $\theta_i$, we assume linearity of the QNM spectrum in the deformations. Introducing the dimensionless spin expansion parameter $\xi = a m$ (equal to $m\chi_f /2$ in units $2M=1$) and following~\cite{Cardoso:2019mqo,McManus:2019ulj}, we parametrize the QNM frequencies as 
\begin{equation}
    2M\omega = 2M \omega(\bm{\theta} = 0, \xi) + \sum_i p_i \left(d_i^{(0)} + \xi d_i^{(1)}\right) + \xi \sum_i q_i e_i +\mathcal{O}\big(\xi^2\big)\,.
    \label{eq:def-sensitivity-coeffs}
\end{equation}
The frequency $\omega(\bm{\theta} = 0, \xi)$ denotes the GR QNM in the slow-rotation approximation, while $d_i^{(0)}$, $d_i^{(1)}$ and $e_i$ are dimensionless sensitivity coefficients describing the response of the spectrum to the different deformations. Their computation relies on the implicit function theorem applied to the continued fraction function, as detailed in App.~\ref{app:sensitivities}. 

\begin{figure}[!htb]
    \centering
    \includegraphics{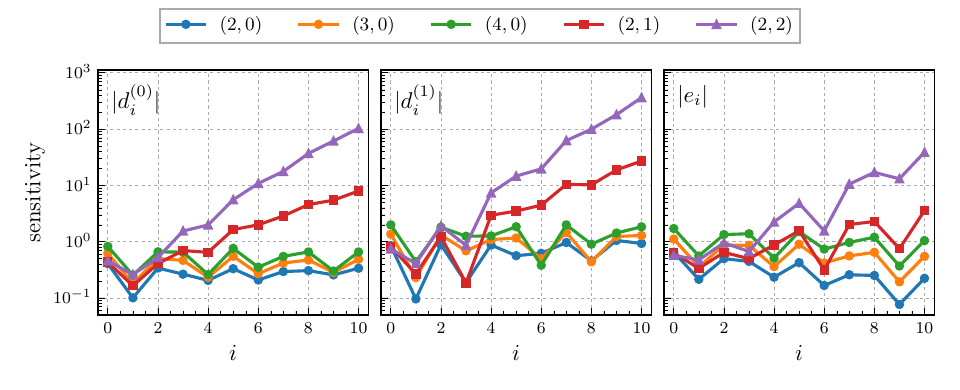}
    \caption{Behavior of the sensitivity coefficients $d_i^{(0)}$, $d_i^{(1)}$ and $e_i$ as sequences of $i$. The various colors correspond to different QNMs, indexed by their $(\ell, n)$ values. 
        The forecast of Sec.~\ref{sec:ET-forecast} uses only fundamental modes ($n=0$), and the overtones are shown for comparison.}
    \label{fig:sensitivities}
\end{figure}

In~\eqref{eq:def-sensitivity-coeffs}, the frequency $\omega(\bm{\theta} = 0, \xi)$ is replaced by the exact Kerr QNM value $\omega^{\text{Kerr}}$, as in parametrized ringdown tests~\cite{Gossan:2011ha,Meidam:2014jpa,Carullo:2018sfu}. The spin expansion is then used only for the deviation, as in~\cite{Pacilio:2023mvk,Maenaut:2024oci}, whereas ParSpec~\cite{Maselli:2019mjd,Carullo:2021dui} expands the GR part as well. In Fig.~\ref{fig:sensitivities}, we show the coefficients $d_i^{(0)}$, $d_i^{(1)}$ and $e_i$ up to $i=10$, indexed by the values of $(\ell, n)$. We see that the sensitivities do not decrease with $i$: on the contrary, they even increase with $i$ for the overtones~\cite{Hirano:2024fgp}. This differs from the monomial basis $(r_H/r)^j$ of~\cite{Cardoso:2019mqo}, whose elements are suppressed as $(2/3)^j$ at the light ring, while $|T_i|\le1$ on the whole exterior. This high sensitivity of QNM overtones to small-scale modifications of the potential is a typical characteristic of black hole spectral instability~\cite{Jaramillo:2020tuu,Cheung:2021bol}.

\section{Prospects with ET: setup}
\label{sec:ET-forecast}

In the previous section, we have proposed a way to parametrize deviations from GR in the QNM spectrum of a rotating BH. This parametrization relies on the crucial assumption that isospectrality is still satisfied in the modified theory. Assuming deviations from GR are small, we obtained sensitivity coefficients that describe the linear relation between the QNM spectrum variations and the parameters $p_i$ and $q_i$ that enter the superpotential. We now wish to forecast the possibility of detecting the considered parametrized deviations using the future Einstein Telescope, and describe the setup used for this purpose.

\subsection{Modeling ringdown data}
\label{sec:ringdown-model}

For our analysis, we consider a \enquote{golden event} (a rare loud ringdown of a binary BH coalescence), observed by ET in the misaligned-2L configuration. The main constraint on its parameters comes from the fact that our analysis is linear in spin, which requires the remnant spin $\chi_f$ to be roughly \num{0.1} in order to have at most a few \si{\percent} of error. While this value for the remnant spin is much below what is expected for ET forecasts~\cite{Bhagwat:2023jwv,KAGRA:2021duu,Hofmann:2016yih}, we emphasize that the present result constitutes a proof of principle that we aim to extend to more realistic spins in future work, and that the obstruction to this extension is only technical. Indeed, the theoretical work we base our analysis on already goes up to quadratic order in spin~\cite{Franchini:2023xhd}, and going further is simply a matter of dealing with highly complex expressions.

In order to have a small remnant spin, we require the BH binary to have unequal masses and spins anti-aligned with the orbital angular momentum. The mass asymmetry also strongly excites the higher harmonics that we consider below~\cite{Kamaretsos:2011um,London:2014cma}. We take a mass ratio $q=5$ and spins $\chi_1=\chi_2=-0.5$, which give a remnant spin $\chi_f=0.112$~\cite{Rezzolla:2007rz}. At this spin, the terms of order $\chi_f^2$ that we neglect in the deviation are at most a few percent. We consider a remnant mass $M_f = \SI{70}{\solarmass}$ in the detector frame, which is typical of ET golden events~\cite{Bhagwat:2023jwv}, and place the QNMs considered in the most sensitive band of ET (see Fig.~\ref{fig:et-noise}). We take the distance to be \SI{129}{\mega\parsec}, so that the ringdown signal-to-noise ratio (SNR), averaged quadratically over orientations, is $200$ (the median over orientations is $157$, and the central \SI{68}{\percent} range is $72$--$278$).

Following~\cite{Berti:2005ys,Gossan:2011ha}, we model the ringdown as a sum of damped sinusoids:
\begin{equation}
    \begin{aligned}
        h_+(t) &= \sum_{\ell m n} \mathcal{A}_{\ell m n}\, e^{-t/\tau_{\ell m n}} \cos\big(2\pi f_{\ell m n} t + \phi_{\ell m n}\big)\, \mathcal{Y}_+^{\ell m}(\iota)\,,\\
        h_\times(t) &= \sum_{\ell m n} \mathcal{A}_{\ell m n}\, e^{-t/\tau_{\ell m n}} \sin\big(2\pi f_{\ell m n} t + \phi_{\ell m n}\big)\, \mathcal{Y}_\times^{\ell m}(\iota)\,.
    \end{aligned}
    \label{eq:fit-modes}
\end{equation}
Each mode is labeled by the multipole numbers $\ell$, $m$ and the overtone number $n$. Let us define the various quantities we have introduced.
\begin{itemize}
    \item The amplitudes $\mathcal{A}_{\ell m n}$ and phases $\phi_{\ell m n}$ depend on the nonlinear merger and are obtained in practice from fits to numerical-relativity simulations.
    \item The frequencies $f_{\ell m n}$ and damping times $\tau_{\ell m n}$ are the real and imaginary parts of the QNM frequencies, namely $\omega_{\ell m n}=2\pi f_{\ell m n}-i/\tau_{\ell m n}$.
    \item For a non-precessing binary, equatorial symmetry ($h_{\ell,-m}=(-1)^\ell h^*_{\ell m}$) ties each mode to its mirror\footnote{This symmetry only reduces the number of independent amplitudes and phases, allowing us to restrict our analysis to modes with positive $m$. Since our deformation preserves isospectrality, the frequencies are the same for axial and polar perturbations. The analysis of frequency deviations presented below could therefore also be extended to precessing binaries, by including the negative-$m$ modes with independent amplitudes and phases, without introducing additional independent QNM frequencies. We would use spin-weighted spherical harmonics and neglect spherical-spheroidal mixing. The mixing coefficients are of order $\chi_f M\omega$, i.e.\ a few percent here, and they only affect the angular factors, not the QNM frequencies.}, and the angular factors are $\mathcal{Y}^{\ell m}_{+,\times}(\iota)={}_{-2}Y_{\ell m}(\iota,0)\pm(-1)^\ell\,{}_{-2}Y_{\ell,-m}(\iota,0)$, with $\iota$ the angle between the remnant spin and the line of sight.
\end{itemize}
We keep four modes: the 220, 330, 210 and 440, starting $10M$ after the peak of the strain amplitude, as in~\cite{Bhagwat:2023jwv}. By then the overtones have largely decayed, which allows us to neglect them. When the sky position, the inclination and the polarization angle are known, the model~\eqref{eq:fit-modes} has 16 parameters (the azimuth is absorbed into the phases): an amplitude, a phase, a frequency and a damping time per mode.

\subsection{Fisher analysis}
\label{sec:fisher-summary}

We now use this ringdown model to estimate how accurately the QNM frequencies can be measured and how well deviations from GR can be constrained. We consider a setup in which the remnant mass and spin are inferred from the ringdown alone, without information from the inspiral, following similar studies in BH spectroscopy~\cite{Gossan:2011ha,Meidam:2014jpa,Carullo:2018sfu,Isi:2019aib,LIGOScientific:2021sio,Maselli:2023khq}. This is motivated by the fact that few complete waveform models exist in modified gravity, and none in theories that maintain isospectrality, so that an inference of the remnant parameters from the inspiral might be biased. With four measured QNMs, we will have 8 real measurements: the frequencies $f_{\ell m n}$ and damping times $\tau_{\ell m n}$. 

We forecast the measurement errors with the Fisher matrix formalism~\cite{Finn:1992wt,Cutler:1994ys,Vallisneri:2007ev}, detailed in App.~\ref{app:fisher}. We take the orientation (sky position, inclination, polarization angle and azimuth) of the golden event to be known from the full signal, but we do not assume a specific one: instead, we draw 2000 random orientations (see App.~\ref{app:fisher}) and perform the analysis for each of them. For each orientation, we compute the Fisher matrix of the 16 parameters of the model~\eqref{eq:fit-modes}, evaluated at the GR signal, and marginalize over the amplitudes and phases. This yields the information $I_\omega$ on the four complex frequencies. These frequencies depend on the remnant mass and spin and, through the sensitivity coefficients of Sec.~\ref{sec:sensitivity-coeffs}, on the deformation coefficients $\bm\theta$. A change of variables gives the Fisher matrix of $(\bm\theta,M_f,\chi_f)$, and we marginalize over $M_f$ and $\chi_f$, which we do not take from the inspiral. 

The resulting Fisher matrix $F_{\bm\theta}$, given in~\eqref{eq:Ftheta}, quantifies the information on the deformation that no change of mass and spin can mimic. Since four complex frequencies give eight real numbers, two of which fix the mass and spin, $F_{\bm\theta}$ has rank at most six. Hence, a single event constrains at most six combinations of $\bm\theta$\footnote{The other combinations of $\bm\theta$ are constrained only by the prior.}, and, given the expected errors on the measured QNMs, the number actually measured is much lower. We will therefore be interested not in how many parameters can be measured, but in which \emph{combination of parameters} gives a deformation for which ET measurements yield an important information gain.

\subsection{Prior for the Chebyshev coefficients}
\label{sec:prior-chebyshev}

As discussed above, a single event cannot constrain all combinations of deformation coefficients. Since we are interested in the information gain provided by the data, we must compare it with our prior knowledge of the deformation functions. In Sec.~\ref{sec:chebyshev-series}, we have used Chebyshev series decomposition for the deformation functions $h_0$ and $h_1$, since such series allow one to represent a broad class of functions with just a handful of coefficients. We now construct a physically motivated prior for these coefficients.

The results we obtain should not depend on the truncations $N_\text{max}$ and $M_\text{max}$ of the Chebyshev series that make up $h_0$ and $h_1$. However, as we have seen in Sec.~\ref{sec:sensitivity-coeffs}, the sensitivity coefficients $d_i^{(0)}$, $d_i^{(1)}$ and $e_i$ do not decrease with $i$. This means that a high-order coefficient moves the frequencies as much as a low-order one. Setting the coefficients to zero beyond some order amounts to a prior of zero width on them: it asserts that they vanish whatever the data, and the results would then depend on where the series is truncated. Instead, we use an explicit prior, informed by the shape of the evolution of the Chebyshev coefficients that represent a function (see Fig.~\ref{fig:chebychev-decomposition:coefficients} and Sec.~\ref{sec:chebyshev-series}).

\begin{figure}[!htb]
    \centering
    \includegraphics{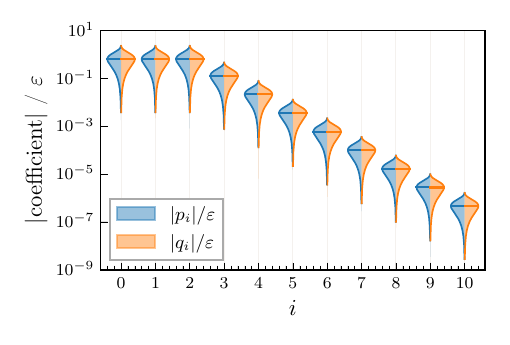}
    \caption{Marginal prior distributions of the Chebyshev coefficients $p_i$ and $q_i$ for a plateau $i_p=2$ and a decay $\varrho=6$, conditioned on $\sum_ip_i=\sum_iq_i=0$. The priors on $p_i$ and $q_i$ have the same shape, and their normalizations, fixed in App.~\ref{app:normalization-constants}, are nearly equal.}
    \label{fig:prior}
\end{figure}

We discussed earlier the usual shape of the coefficients of the Chebyshev decomposition of a function: they first follow a plateau up to $i=i_p$, and then decay rapidly with the coefficient index at a rate $\varrho$. For deformations with poles or branch points, the decay is geometric. The prior we use reproduces this behavior. We start from an independent Gaussian prior of zero mean on each coefficient:
\begin{equation}
    p_i\sim\mathcal N\big(0,s_i^2\big)\,,\qquad q_i\sim\mathcal N\big(0,\tilde s_i^2\big)\,.
\end{equation}
The standard deviations share the same shape $\hat s_i$ and differ only by an overall constant:
\begin{equation}
    s_i=\varepsilon\,\mathcal N_0\,\hat s_i\,,\qquad
    \tilde s_i=\varepsilon\,\mathcal N_1\,\hat s_i\,,\qquad
    \hat{s}_i=\begin{cases}1, & i\le i_p\,,\\ \varrho^{-(i-i_p)}, & i>i_p\,.\end{cases}
    \label{eq:prior-widths}
\end{equation}
Here, the parameter $\varepsilon$ sets the size of the deformation, and $\mathcal N_0$ and $\mathcal N_1$ are normalization constants, defined in App.~\ref{app:normalization-constants}. We then condition this prior on the constraints~\eqref{eq:zero-sum}. The result is again a Gaussian of zero mean with a block-diagonal covariance $\Sigma_p=\mathrm{diag}(\Sigma^{(0)},\Sigma^{(1)})$ given in App.~\ref{app:prior-conditioned}. Finally, the prior depends on three parameters: $\varepsilon$, $i_p$ and $\varrho$. We take $i_p=2$, $\varrho=6$ and $N_\text{max}=M_\text{max}=10$ by default in the rest of this work. The prior is shown in Fig.~\ref{fig:prior} for these values.

In the following, we will investigate how many combinations of the deformation parameters $p_i$ and $q_i$ can be measured, i.e.\ constrained by the data beyond the prior. In general, this statement will depend on all three parameters $\varepsilon$, $i_p$ and $\varrho$, but they will play different roles. The parameter $\varepsilon$ describes the relative deviation with respect to GR: it will be free and we expect to find a threshold value $\varepsilon_*$ below which no combination of the deformation coefficients can be statistically measured. On the contrary, $i_p$ and $\varrho$ describe the typical shape of deformations and we expect the result to depend only weakly on their values.

\section{Prospects with ET: results}
\label{sec:ET-results}

In the previous section, we have constructed the Fisher matrix $F_{\bm\theta}$ of the deformation coefficients for a fit of four QNMs to the ringdown measured by ET, and proposed a well motivated prior on these coefficients. We now proceed in two steps. First, we compare the principal directions of $F_{\bm\theta}$ with the prior to find the combination of the coefficients $\theta_i$ that ET data can measure, which we call $\Phi$. For this combination to be meaningful, it should depend only weakly on the prior parameters $i_p$ and $\varrho$ and on the orientation of the golden event. Second, we perform a \enquote{reduced fit} of $M_f$, $\chi_f$ and $\Phi$ with flat priors, which gives the precision on $\Phi$, and we forecast how well modified gravity can be constrained by combining several events.

\subsection{Measured combination}
\label{sec:fisher-results}

The combinations of coefficients that the data measure beyond the prior follow from the eigensystem of $F_{\bm\theta}$. Its eigenvectors, however, depend on the parametrization: rescaling a coefficient together with its Chebyshev polynomial leaves the deformation unchanged but changes $F_{\bm\theta}$. A reference is therefore needed, and the natural one is the prior. Principal component analysis of Fisher matrices is standard in cosmology~\cite{Huterer:2002hy}, and its prior-whitened version measures the information gained over the prior~\cite{Raveri:2018wln}. It has been used for parametrized post-Newtonian tests~\cite{Pai:2012mv,Saleem:2021nsb} and for the reconstruction of ringdown potentials~\cite{Volkel:2022aca}.

We introduce the whitened matrix as $\tilde{F}_{\bm{\theta}}$, with
\begin{equation}
    \tilde{F}_{\bm{\theta}} = \Sigma_p^{1/2} F_{\bm{\theta}} \Sigma_p^{1/2} \,,
\end{equation}
where $\Sigma_p^{1/2}$ is the symmetric square root of the block-diagonal covariance $\Sigma_p$ introduced in Sec.~\ref{sec:prior-chebyshev}. Since $\Sigma_p$ vanishes along the two directions excluded by~\eqref{eq:zero-sum}, so does $\tilde F_{\bm\theta}$, and its eigenvectors with nonzero eigenvalues automatically satisfy the constraints. Then, we solve the eigenvalue equation\footnote{Equivalently, on the hyperplane~\eqref{eq:zero-sum}, where $\Sigma_p$ is invertible, this amounts to solving a generalized eigenvalue equation for $F_{\bm{\theta}}$:
    \begin{equation*}
        F_{\bm{\theta}} u_k = \mu_k \Sigma_p^{-1} u_k \,.
    \end{equation*}
}
\begin{equation}
    \tilde{F}_{\bm{\theta}} v_k = \mu_k v_k \,.
\end{equation}
Each eigenvector is a combination of the deformation coefficients in $\bm{\theta}$, and each eigenvalue $\mu_k$ is the ratio of the information that the data bring on this combination to that of the prior. If an eigenvector has $\mu_k \gg 1$, then it is constrained by the data. If it has $\mu_k \ll 1$, then any constraint on its value comes from the prior we imposed. We count a combination as measured when $\mu_k>1$: in this case, the data at least halve its prior variance.

\begin{figure}[!htb]
    \centering
    \includegraphics{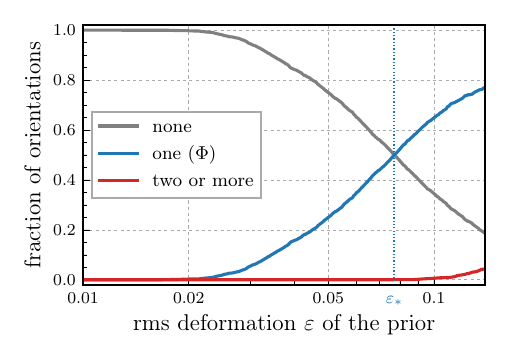}
    \caption{Number of statistically relevant combinations of deformation coefficients, as a function of the prior parameter $\varepsilon$. We find a threshold value of $\varepsilon$ above which more than half of the orientation samples have at least one measured combination, dubbed $\Phi$. We stop the analysis once linearity of the modes in the deformation coefficients is no longer valid.}
    \label{fig:measured-fractions}
\end{figure}

Since we are dealing with 2000 Fisher matrices with random orientations, we solve the eigenvalue problem for each of these and report the number of measured combinations for each of them. This is shown in Fig.~\ref{fig:measured-fractions}. We then define $\varepsilon_*$ as the threshold in $\varepsilon$ such that at least \SI{50}{\percent} of orientations have at least one measured combination $\Phi$. This combination depends only weakly on the orientation (see below). We define it as the leading eigenvector of the Fisher matrix averaged over orientations, normalized to unit length, and write $\Phi$ the amplitude of a deformation along it:
\begin{equation}
    \Phi = \sum_{i=0}^{N_\text{max}} \Phi^p_i p_i  +  \sum_{i=0}^{M_\text{max}} \Phi^q_i q_i \,.
\end{equation}
We write $\bm\Phi=(\Phi^p_i,\Phi^q_i)$ for the unit direction: the amplitude $\Phi$ then satisfies $\Phi=\bm\Phi\cdot\bm\theta$.

The present analysis yields
\begin{equation}
    \varepsilon_* = \num{0.077} \,.
\end{equation}
This means that, for half of the sampled orientations, the data measure one combination $\Phi$ as soon as the typical (rms) relative size of the deformations allowed by the prior reaches about \SI{8}{\percent}. A second combination is measured only for a small fraction of orientations, about \SI{4}{\percent} at $\varepsilon=0.14$. A complementary question is how well a given deformation from GR could be measured using BH spectroscopy with ET. It is addressed in Sec.~\ref{sec:checks}, by performing a reduced fit of the final mass, spin and deformation $\Phi$ directly with flat priors.

\begin{figure}[!htb]
    \centering
    \includegraphics{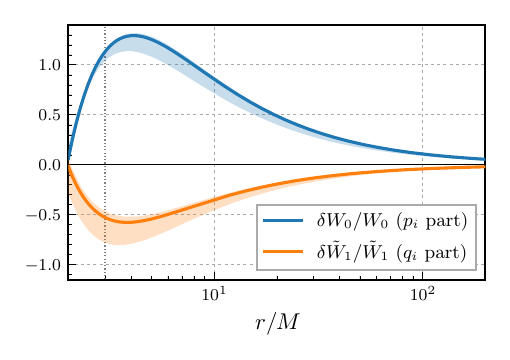}
    \caption{Relative deviations $\delta W/W$ of the superpotential for the combination $\Phi$. The band shows the spread over orientations. We can see that the shape of $\Phi$ is mostly orientation-independent. We note that the two relative deviations take small nonzero values at the horizon ($\delta W_0/W_0\simeq0.06$ and $\delta\tilde W_1/\tilde W_1\simeq-0.02$), which leave the potential unchanged there since $W_0$ and $\tilde W_1$ vanish at the horizon.}
    \label{fig:Phi-plot}
\end{figure}

In Fig.~\ref{fig:Phi-plot}, we plot the relative deviations $\delta W/W$ of the superpotential for the combination $\Phi$ over the black hole exterior. We see that it corresponds to a bump just outside the black hole's light ring (peaking near $r\simeq4M$) and vanishes at infinity, as imposed by~\eqref{eq:zero-sum}. This agrees with previous studies, which found that the ringdown mostly constrains the potential near the light ring~\cite{Volkel:2022khh,Thomopoulos:2025nuf}. The deformations in $W_0$ and $\tilde W_1$ have opposite signs. Furthermore, we see that its spread in orientations is limited, which strengthens the physical meaning of this deformation. Here and below, bands show the spread over orientations (central \SI{68}{\percent}).

\subsection{Robustness to the prior}
\label{sec:prior-robustness}

\begin{figure}[!htb]
    \centering
    \begin{subfigure}{0.48\textwidth}
        \centering
        \includegraphics{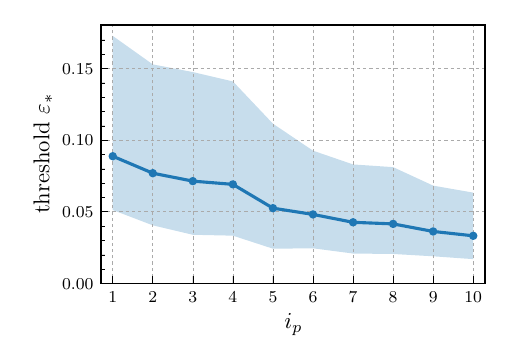}
        \caption{Threshold $\varepsilon_*$.}
        \label{fig:phi-ip:threshold}
    \end{subfigure}
    \hfill
    \begin{subfigure}{0.48\textwidth}
        \centering
        \includegraphics{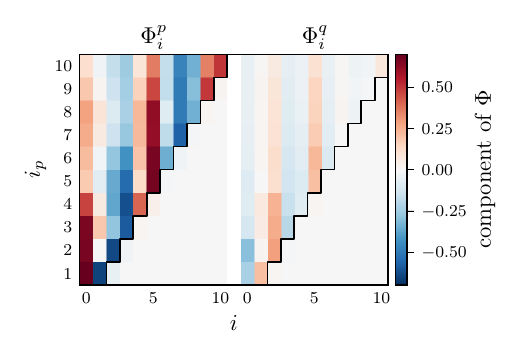}
        \caption{Components of $\Phi$.}
        \label{fig:phi-ip:components}
    \end{subfigure}
    \caption{Dependence of the measured combination on the plateau $i_p$ of the prior, for a decay $\varrho=6$ and eleven Chebyshev coefficients. \subref{fig:phi-ip:threshold} The threshold $\varepsilon_*$ above which $\Phi$ is measured: the line is the median over orientations and the band its spread. \subref{fig:phi-ip:components} The components $\Phi^p_i$ and $\Phi^q_i$ of the unit direction $\bm\Phi$. The staircase marks the end of the plateau, $i=i_p$.}
    \label{fig:effect-i_p}
\end{figure}

We now check how strongly this combination depends on the choice of plateau size $i_p$ and decay rate $\varrho$. Two metrics allow us to study this: the threshold on the deformation size $\varepsilon_*$ and the decomposition of the best-measured direction onto the coefficients $(p_i, q_i)$. Concerning the decay rate, we find that it has very little effect on both of them: for $i_p=2$ and $\varrho$ between $2$ and $10$, the threshold $\varepsilon_*$ varies between $\num{0.075}$ and $\num{0.077}$, and the overlap of the measured direction with $\Phi$ stays above $0.97$. For the plateau size $i_p$, we illustrate its effect in Fig.~\ref{fig:effect-i_p}. We find that its effect on $\varepsilon_*$ is weak, as shown in Fig.~\ref{fig:phi-ip:threshold}: the spread over orientations is much larger. Its effect on the coefficients of $\Phi$ is larger, as shown in Fig.~\ref{fig:phi-ip:components}, since a longer plateau gives more weight to the higher-order coefficients.\footnote{The oscillation of the components with $i$ reflects where the frequencies are most sensitive to the deformation: for a sensitivity concentrated at $x=x_0$, $\partial\omega/\partial p_i\propto T_i(x_0)=\cos(i\arccos x_0)$. Fits of the sensitivity coefficients give $r\simeq4$--$5.5M$ for the $p_i$ and $r\simeq2.2$--$2.8M$ for the $q_i$.} These change smoothly with $i_p$. Each coefficient keeps its sign once it is inside the plateau, except the small components $\Phi^p_1$ and $\Phi^q_1$, and its magnitude decreases slowly as more terms share the unit norm. No qualitative modification appears when terms are added.

\subsection{Reduced fit and MCMC check}
\label{sec:checks}

The analysis of Sec.~\ref{sec:fisher-results} asks whether ET data teach us anything about deviations of the QNM spectrum that no change of mass and spin can mimic, beyond our prior expectation. It finds one deviation, $\Phi$, above a deformation size $\varepsilon_*$, and fixes its shape. We now ask how well a deformation of that shape is constrained by the data alone, which sets the size needed to detect it. To this end, we perform a reduced fit with three parameters, the remnant mass $M_f$ and spin $\chi_f$ and the amplitude $\Phi$, with flat priors, as in a theory-agnostic analysis of ET data. As before, we marginalize over the amplitudes and phases, and we map the eight frequencies and damping times onto these three parameters.

We evaluate the Fisher matrix at the GR signal and find that the data constrain $\Phi$ around $\Phi=0$ with a standard deviation whose median over orientations is $\sigma(\Phi) = \num{0.060}$. This value is consistent with the threshold $\varepsilon_*$ of the previous section. Indeed, given the prior of Sec.~\ref{sec:prior-chebyshev}, the prior on $\Phi$ is a Gaussian of width $s_\Phi\varepsilon$, with\footnote{Here, the inverse is defined only in the hyperplane where~\eqref{eq:zero-sum} holds.}
\begin{equation}
    s_\Phi \varepsilon = \left(\bm\Phi^{\rm T}\Sigma_p^{-1}\bm\Phi\right)^{-1/2} \,,
\end{equation}
where $s_\Phi=\num{0.763}$. The data measure $\Phi$ when its error is smaller than this prior width, i.e.\ for $\varepsilon > \sigma(\Phi)/s_\Phi \simeq \num{0.079}$, which is very close to $\varepsilon_* = \num{0.077}$ (the small difference comes from $\Phi$ being fixed, while the analysis of Sec.~\ref{sec:fisher-results} uses the best direction of each orientation).

\begin{figure}[!htb]
    \centering
    \includegraphics{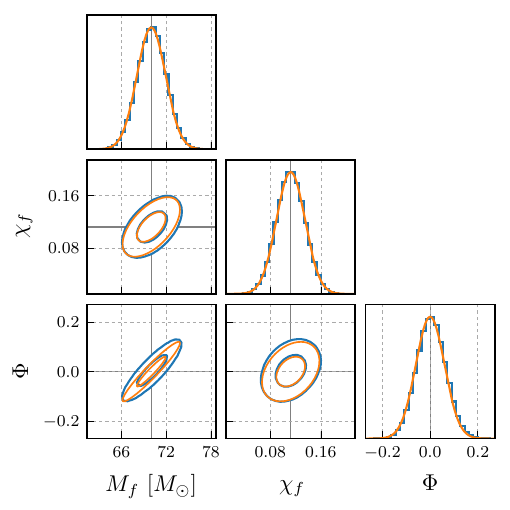}
    \caption{Posterior of the reduced fit for the golden event at a typical orientation ($\sigma(\Phi)$ and ringdown SNR at their medians), misaligned 2L, noise-free GR injection. The amplitudes and phases are marginalized. Blue: MCMC with 2D contours enclosing \SI{39}{\percent} and \SI{86}{\percent} of the samples (the $1\sigma$ and $2\sigma$ levels of a 2D Gaussian). Orange: Fisher matrix, with its $1\sigma$ and $2\sigma$ ellipses. Grey: injected values.}
    \label{fig:MCMC}
\end{figure}

We confirm our Fisher matrix analysis by performing a Markov-chain Monte Carlo (MCMC) analysis. We sample the full likelihood of the reduced fit at a typical orientation for which $\sigma(\Phi)$ is very close to its median. The model has 11 parameters: the three parameters of the reduced fit and the 8 amplitudes and phases of the excited QNMs. The results are shown in Fig.~\ref{fig:MCMC}. The MCMC gives $\sigma(\Phi)=\num{0.0607}$, less than \SI{1}{\percent} above the Fisher value $\num{0.0602}$ at this orientation, which confirms the validity of the Fisher analysis. We observe a degeneracy between $M_f$ and both $\chi_f$ and $\Phi$ which depends on the orientation: most of the frequency shifts of $\Phi$ can be absorbed by a change of the mass and spin.

We also investigated a situation in which we consider that the mass and spin are measured independently, for instance using the signal from the inspiral phase. We find that this improves the constraint on $\Phi$ by a factor of $2$ to $5$. However, this requires inspiral waveforms in modified theories, which constitutes a strong challenge (see e.g.~\cite{Sennett:2016klh,Bernard:2022noq,Shiralilou:2021mfl,Bernard:2023eul,vanGemeren:2023rhh,Julie:2024fwy,Creci:2024wfu,Dones:2025zbs,Dones:2025wvr} for binary systems with comparable masses), and has not been realized yet for theories that preserve isospectrality.

For data analysis, Table~\ref{tab:phi-sensitivity} gives the shift of each mode per unit $\Phi$,\footnote{Inserting $p_i=\Phi\,\Phi^p_i$ and $q_i=\Phi\,\Phi^q_i$ in~\eqref{eq:def-sensitivity-coeffs} gives $2M\,\delta\omega=\Phi\big[\sum_i\Phi^p_i d^{(0)}_i+\xi\sum_i\big(\Phi^p_i d^{(1)}_i+\Phi^q_i e_i\big)\big]$. Dividing by 2 and using $\xi=m\chi/2$ yields $a_{\ell n}=\frac12\sum_i\Phi^p_i d^{(0)}_i$ and $b_{\ell n}=\frac14\sum_i\big(\Phi^p_i d^{(1)}_i+\Phi^q_i e_i\big)$.} so that $\Phi$ can be included as a single parameter in a ringdown fit.

\begin{table}
    \caption{Shift of the QNM frequencies per unit $\Phi$, $M\omega_{\ell mn}=M\omega^{\rm Kerr}_{\ell mn}+\Phi\,(a_{\ell n}+m\chi\,b_{\ell n})$, at linear order in $\Phi$ and in spin (${\rm Im}\,\omega<0$), for low remnant spins. The last two columns give the fractional shifts of the frequency and damping time at $\chi_f=0.112$. The $(2,1,0)$ and $(2,2,0)$ modes share the same coefficients.}
    \label{tab:phi-sensitivity}
    \begin{ruledtabular}
        \begin{tabular}{c r r r r c c}
            $(\ell,m,n)$ & ${\rm Re}\,a_{\ell n}$ & ${\rm Im}\,a_{\ell n}$ & ${\rm Re}\,b_{\ell n}$ & ${\rm Im}\,b_{\ell n}$ & $\partial\ln f/\partial\Phi$ & $\partial\ln\tau/\partial\Phi$ \\
            \hline
            $(2,2,0)$ & $0.2375$ & $-0.0220$ & $-0.3503$ & $0.0482$ & $0.41$ & $-0.13$ \\
            $(3,3,0)$ & $0.3577$ & $-0.0180$ & $-0.5666$ & $0.0443$ & $0.27$ & $-0.03$ \\
            $(2,1,0)$ & $0.2375$ & $-0.0220$ & $-0.3503$ & $0.0482$ & $0.52$ & $-0.19$ \\
            $(4,4,0)$ & $0.4723$ & $-0.0166$ & $-0.8247$ & $0.0433$ & $0.12$ & $0.03$ \\
        \end{tabular}
    \end{ruledtabular}
\end{table}

\subsection{Several events}
\label{sec:stacking}

Now, the question we want to address is the inverse problem: what size should a deviation from GR be to be measured by ET using BH spectroscopy? We performed both analyses with the injection of a GR signal with $\Phi=0$. Since the QNM frequencies are linear in the coefficients, a true deformation shifts the center of the posterior by its own value, and its width only through the waveform derivatives at the shifted frequencies: we find that recomputing $\sigma(\Phi)$ at $|\Phi|\le0.1$ changes it only by $3$--$6\%$. Therefore, we can use the value of $\sigma(\Phi)$ obtained with GR injection in order to make predictions for the detectability of a deviation from GR. 

For a single golden event, the median standard deviation (over orientations) on $\Phi$ is $\sigma(\Phi)\simeq 0.060$, as discussed in Sec.~\ref{sec:checks}. A deviation can thus be detected at the $3\sigma$ level if its amplitude is $\Phi\simeq3\sigma(\Phi)\simeq\num{0.18}$. Since a unit $\Phi$ changes $W_0$ by $1.09$ and $\tilde W_1$ by $0.42$ (see App.~\ref{app:normalization-constants}), this corresponds to an rms change of about \SI{20}{\percent} in $W_0$ and \SI{8}{\percent} in $\tilde W_1$. 

We now consider a set of $N_{\rm ev}$ events with the same properties as the golden event of Sec.~\ref{sec:ringdown-model}, but different orientations. Denoting by $\sigma_i$ the error on $\Phi$ for the $i$-th event, the error $\sigma_{N_{\rm ev}}$, obtained by combining the independent measurements, is given by 
\begin{equation}
    \frac{1}{\sigma_{N_{\rm ev}}^2} = \sum_i \frac{1}{\sigma_i^2} \qq{so} \sigma_{N_{\rm ev}} = \left( N_{\rm ev} \expval{\frac{1}{\sigma_i^2}} \right)^{-1/2} \,.
\end{equation}
where the average is taken over the source orientations. We find $\expval{1/\sigma_i^2}^{-1/2} = \num{0.043}$. 
Therefore, for a sufficiently large number of events, the combined error on $\Phi$ scales as $\num{0.043}/\sqrt{N_{\rm ev}}$, which is smaller than the median single-event error divided by $\sqrt{N_{\rm ev}}$: the combined error is dominated by the best-oriented events. For a small number of events, the typical combined error is somewhat larger, as such events may be missing. A detection of $\Phi$ with an expected significance of $3\sigma$, i.e.\ $\Phi=3\times\num{0.043}/\sqrt{N_{\rm ev}}$, then requires
\begin{equation}
    N_{\rm ev} \simeq \left( \frac{\num{0.13}}{\Phi} \right)^2 \,.
\end{equation}
A deformation $\Phi=\num{0.1}$, which corresponds to a change of about \SI{11}{\percent} in $W_0$ and \SI{4}{\percent} in $\tilde W_1$, could be detected at the $3\sigma$ level with about two golden events. However, for such a small number of events, the actual sensitivity depends significantly on their orientations. We therefore expect that typically two to four golden events, such as the one described in Sec.~\ref{sec:ringdown-model}, would be required.\footnote{This assumes that the coefficients $p_i$, $q_i$ are the same for all events: they are fixed in units of the remnant mass. In principle, for a theory with a coupling length $L$, they would scale as powers of $L/M_f$ and therefore differ between events. This should be taken into account for a more precise forecast of a combination of events.}

\section*{Conclusion}

Black hole spectroscopy is a valuable tool to test GR using the ringdown signal of a BH binary merger. While current detectors already reach the precision required to obtain the first bounds on deviations from this theory, either through high-SNR golden events~\cite{LIGOScientific:2025wao} or the combination of several observations~\cite{LIGOScientific:2026oim}, future detectors such as Cosmic Explorer or Einstein Telescope should measure several modes and allow for much tighter constraints on these deviations. Several paths exist to obtain quantitative bounds on deviations from GR using BH spectroscopy.

A first path, fully agnostic, consists in inferring the remnant mass and spin from the dominant mode, usually the 220 mode, assuming GR. The test of GR is then a consistency check: whether the other measured modes agree with the values that GR predicts for this mass and spin. Another way is to propose a theory of modified gravity, study perturbations around rotating BH solutions, compute the QNM spectra, and finally to fit the ringdown signal to these spectra. This has the major drawback that many theories exist and that it is technically challenging to compute modes in even one case, which implies that obtaining bounds for many theories is too difficult. Furthermore, most modified theories break isospectrality: for generic binaries, the spectrum contains at least twice as many modes because of doublets that are very hard to resolve with the few cycles of the ringdown~\cite{Silva:2026jih}.

In this work, we propose a third way, built upon two requirements. First, the deviation should be a consistent deformation of the whole spectrum, as would arise from a modification of the field equations, in order to go beyond a check of the null hypothesis. Second, it should preserve isospectrality, in order to avoid doubling the number of parameters. To do so, we take inspiration from the parametrized ringdown framework~\cite{Cardoso:2019mqo}: we perturb directly the potentials, without justifying this by a modified action. More precisely, in order to maintain isospectrality, we modify the superpotential from which both the axial and the polar potentials derive. This is made possible in the case of rotating BHs thanks to a recent work by Franchini~\cite{Franchini:2023xhd}, which however requires an expansion in spin.

To stay as general as possible, we parametrize deviations in the superpotential by decomposing them onto Chebyshev polynomials. We then find out how much the QNM spectrum changes with each coefficient, defining sensitivity coefficients, as in~\cite{Cardoso:2019mqo}. The next step is to predict how much of a deviation ET could measure: to do this, we start by identifying the combination of coefficients to which ET will be the most sensitive, using a prior-whitened principal component analysis of the Fisher matrix. We identify a single deviation $\Phi$, corresponding to a bump near the light ring.

We end up with a reduced fit of the ringdown that recovers only the remnant mass, spin and $\Phi$: we find that, for a single golden event, the median (over orientations) standard deviation on $\Phi$ is $\sigma(\Phi) = \num{0.060}$. This implies that a \SI{20}{\percent} deformation of the superpotential near the light ring, although beyond the reach of current ringdown-only analyses, which measure subdominant modes with a precision of tens of percent~\cite{LIGOScientific:2025wao}, could be detected at $3\sigma$ with a single golden event. With five golden events, a deformation $\Phi\gtrsim\num{0.06}$ could be detected at $3\sigma$.

We provide, in Tab.~\ref{tab:phi-sensitivity}, the parametrization of the QNM spectrum that corresponds to the $\Phi$ deformation. This parametrization corresponds to the modification of the potentials (i) that cannot be reproduced by a change of remnant mass and spin and (ii) to which ET is the most sensitive. It can be directly used to test GR using any ringdown test.

The present analysis is a proof of principle rather than a direct forecast, since the theoretical part of our analysis has been restricted to first-order in spin, which excludes most realistic binaries from the possible sources of the golden event. The superpotential is known up to quadratic order in spin~\cite{Franchini:2023xhd}, and we expect higher orders to be obtainable algorithmically (we note that extending the analysis to realistic remnant spins would require going to significantly higher orders in spin, for instance roughly six orders for a remnant spin $\chi_f \simeq 0.5$). We plan to investigate realistic spins in future work. Furthermore, a natural next step would be to input $\Phi$ in a fully numerical fit from numerical relativity in order to check if it can be measured without bias. We will investigate it further in later works.

\section*{Acknowledgments} 

We thank Tito Dal Canton for enlightening discussions about Bayesian inference. E.D. is supported by IBS under the project code IBS-R018-D3. The work of H.R. is supported by the Alexander von Humboldt foundation.

\textbf{Statement on the use of AI.} The authors used Claude Opus 5.5 (Anthropic) to help with symbolical and numerical analysis, cross-checking with their own results to ensure validity, as well as for proofreading and preparing figures. The authors retain full responsibility for checking the AI-assisted material and for the accuracy and integrity of the scientific content presented in this article.

\appendix

\section{Calculation of the sensitivities}
\label{app:sensitivities}

The QNMs computed with Leaver's method are defined as the roots of the continued fraction function 
\begin{equation}
    F(\omega,\bm{\theta},\xi )=0
\end{equation}
where the dependence on the modified gravity parameters $\bm{\theta}$ and on the spin expansion parameter $\xi$ enters through the recursion coefficients $c_n$. For small deviations from GR, the QNM frequencies can be expanded as 
\begin{equation}
    \omega(\bm{\theta}, \xi) = \omega(\bm{\theta} = 0, \xi) + \sum_i \left.\pdv{\omega}{\theta_i}\right|_{\bm{\theta}=0,\,\xi} \theta_i + \dots \,.
    \label{eq:expansion-omega}
\end{equation}
Since the modes $\omega(\bm{\theta}, \xi) $ satisfy 
\begin{equation}
    F(\omega(\bm{\theta}, \xi),\bm{\theta},\xi )=0\,,
\end{equation}
the implicit function theorem gives 
\begin{align}
    \left.\pdv{\omega}{\theta_i}\right|_{\bm{\theta}=0,\,\xi} &= - \left.\frac{\pdv*{F}{\theta_i}}{\pdv*{F}{\omega}}\right|_{\omega = \omega(0, \xi), \, \bm{\theta} = 0,\,\xi} \,\nonumber\\
    &= - \left.\frac{\pdv*{F}{\theta_i}}{\pdv*{F}{\omega}}\right|_{\omega = \omega(0, 0), \, \bm{\theta}=0,\,\xi=0} + \xi \, \dv{}{\xi} \left[-\left.\frac{\pdv*{F}{\theta_i}}{\pdv*{F}{\omega}}\right|_{\omega = \omega(0, \xi), \, \bm{\theta}=0,\,\xi}\right]_{\xi=0}+ \dots \,.
    \label{eq:implicit-functions-omega}
\end{align}
We now derive the sensitivity coefficients introduced in~\eqref{eq:def-sensitivity-coeffs}. The coefficients $d^{(0)}_i$ follow directly from~\eqref{eq:implicit-functions-omega}:
\begin{equation}\label{eq:d0}
    d^{(0)}_i = -\frac{\pdv*{F}{p_i}}{\pdv*{F}{\omega}} 
\end{equation}
To get the remaining coefficients, we introduce the function
\begin{equation}
    G_i(\omega,\xi) = -\frac{\pdv*{F}{\theta_i}(\omega,\bm{\theta}=0,\xi)}{\pdv*{F}{\omega}(\omega,\bm{\theta}=0,\xi)} \,.
\end{equation}
Then, $\xi$ appears explicitly as the second argument of $G_i$ and implicitly through the dependence of $\omega(0,\xi)$ on $\xi$. One has
\begin{equation}
    \dv{}{\xi}G_i\big(\omega(0,\xi),\xi\big) = \pdv{G_i}{\xi}+\dv{\omega(0,\xi)}{\xi}\,\pdv{G_i}{\omega}.
\end{equation}
Using the implicit function theorem once again, one obtains
\begin{equation}\label{eq:d1}
    d^{(1)}_i = \!\begin{aligned}[t]&-\frac{(\pdv*[2]{F}{p_i}{\xi})(\pdv*{F}{\omega}) - (\pdv*{F}{p_i})(\pdv*[2]{F}{\omega}{\xi})}{(\pdv*{F}{\omega})^2} \\&\hspace{0.5cm} + \frac{\pdv*{F}{\xi}}{\pdv*{F}{\omega}}\,\frac{(\pdv*{F}{p_i}{\omega})(\pdv*{F}{\omega}) - (\pdv*{F}{p_i}) (\pdv*[2]{F}{\omega})}{(\pdv*{F}{\omega})^2} \,.\end{aligned}
\end{equation}
For $e_i$, the computation is similar but simpler since $\pdv*{F}{q_i}$ vanishes at $\xi = 0$ for every $\omega$, because the $q_i$ enter only multiplied by $\xi$. The only remaining term is
\begin{equation}\label{eq:e}
    e_i = -\frac{\pdv*[2]{F}{q_i}{\xi}}{\pdv*{F}{\omega}} \,.
\end{equation}
All derivatives in~\eqref{eq:d0}, \eqref{eq:d1}, and~\eqref{eq:e} are evaluated at the Schwarzschild QNM value $\omega^{\text{Schw}}$. In practice, derivatives are evaluated numerically using finite differences. Their validity is checked by varying the step size and the number of terms $N_{\rm cf}$ in the continued fraction.

\section{Fisher matrix analysis}
\label{app:fisher}

In this appendix, we provide further details on the Fisher matrix analysis presented in Sec.~\ref{sec:fisher-summary}.

\subsection{Fisher formalism}

Consider a signal $h(\vartheta)$ that depends on the parameters $\vartheta$, in detector noise $n$. The data is
\begin{equation}
    d = h(\vartheta) + n \,.
\end{equation}
The likelihood is defined as the probability of the data given the parameters: $\mathcal{L}(\vartheta) = p(d|\vartheta)$. For stationary Gaussian noise with one-sided power spectral density $S_n(f)$, the noise $n = d-h$ has the distribution
\begin{equation}
    \mathcal{L}(\vartheta) \propto \exp\left[-\frac12\,(d-h|d-h)\right]\,,
\end{equation}
where the inner product is weighted by the noise:
\begin{equation}
    (a|b) = 4\,\Re\int_{0}^{+\infty} \dd{f}\, \frac{\tilde a(f)\,\tilde b^*(f)}{S_n(f)} \,,
\end{equation}
with $\tilde a(f)$ the Fourier transform of a signal $a(t)$ (which is taken to vanish before the start of the ringdown).

Now, let $\hat{\vartheta}$ be the true parameters. Writing $\vartheta=\hat{\vartheta}+\var{\vartheta}$ and expanding $d-h = n - \partial_i h\,\var{\vartheta^i}+\dots$ gives, up to a constant,
\begin{equation}
    -2\ln\mathcal{L} = \Gamma_{ij}\,\var{\vartheta^i}\,\var{\vartheta^j} - 2\,(n|\partial_i h)\,\var{\vartheta^i} + \dots \,,
\end{equation}
where the omitted terms, of order $(n|\partial_i\partial_j h)\,\var{\vartheta^i}\var{\vartheta^j}$ and $\var{\vartheta}^3$, are negligible at high SNR. We have introduced the Fisher matrix
\begin{equation}
    \Gamma_{ij} = (\partial_i h|\partial_j h) \,.
\end{equation}
The likelihood is then a Gaussian of covariance $\Gamma^{-1}$, centered on $\var{\vartheta^i}=(\Gamma^{-1})^{ij}(n|\partial_j h)$. Over noise realizations, this center scatters with the same covariance $\Gamma^{-1}$.\footnote{This relies on the identity $\langle(n|a)(n|b)\rangle=(a|b)$.} At high SNR, $\Gamma^{-1}$ therefore forecasts the measurement errors, and the eigensystem of $\Gamma$, compared with the prior on the parameters $\vartheta$, tells which combinations of these parameters the data can measure. This approximation can fail at low SNR or when the signal depends non-linearly on the parameters over the range allowed by the data~\cite{Vallisneri:2007ev}: this can be tested using a Markov-chain Monte Carlo (see Sec.~\ref{sec:checks}).

\subsection{Detector parameters}

\begin{figure}[!htb]
    \centering
    \includegraphics{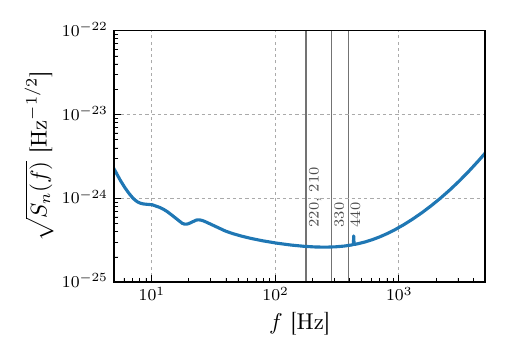}
    \caption{Amplitude spectral density of one \SI{15}{\kilo\metre} L-shaped detector of ET (2025 baseline, high- and low-frequency interferometers combined), the same for both detectors of the 2L. Vertical lines: the frequencies of the four modes of the golden event, near the minimum of the noise (the 210 lies \SI{3.5}{\hertz} below the 220).}
    \label{fig:et-noise}
\end{figure}

Consider a network of detectors with independent noise. In this situation, each detector sees a combination of the two polarizations $h_+$ and $h_\times$. Concretely, for detector $A$, one introduces antenna patterns $F_{+,\times}^A$ such that detector $A$ sees
\begin{equation}
    h_A = F_+^A h_+ + F_\times^A h_\times \,.
\end{equation}
The antenna patterns are set by the sky position and the polarization angle of the event observed, along with the detector's location and orientation. Independence of noise implies that the Fisher matrices are summed over detectors:
\begin{equation}
    \Gamma_{ij}=\sum_A(\partial_i h_A|\partial_j h_A)_A \,.
\end{equation}
Each L-shaped detector of ET combines a high- and a low-frequency interferometer (the \enquote{xylophone}). For the construction of the Fisher matrix, we use the 2025 baseline curves~\cite{ET:curves2025} for \SI{15}{\kilo\metre} arms (Fig.~\ref{fig:et-noise}), summing over the high- and low-frequency interferometers of each detector, and over the two detectors.

Concretely, we draw 2000 random sets of extrinsic parameters at the fixed distance of \SI{129}{\mega\parsec}: an isotropic sky position, an inclination $\iota$ with $\cos\iota$ uniform, and a uniform polarization angle and azimuth. The azimuth and the phase of the 220 mode enter only through one combination\footnote{The azimuth $\varphi_0$ of the observer shifts the phase of mode $(\ell,m)$ by $m\varphi_0$, while the relative phases $\phi_{\ell m n}-(m/2)\phi_{220}$ are fixed by the source~\cite{Forteza:2022tgq}.}, which we draw uniformly. These angles are taken as known, from the full inspiral-merger-ringdown signal: we assume that the propagation of GWs is not modified (in particular, there is no birefringence). For each set, we build the Fisher matrix of the model~\eqref{eq:fit-modes}. Since this model is non-linear in its parameters, the Fisher matrix depends on the point where it is evaluated: we evaluate it at the GR signal, with the Kerr frequencies and damping times of the remnant and the amplitude ratios and relative phases of the numerical relativity fits of~\cite{Forteza:2022tgq}.

Ringdown forecasts usually fix a single orientation~\cite{Bhagwat:2019bwv,Bhagwat:2023jwv} or average the antenna patterns and angular factors analytically~\cite{Cardoso:2019mqo,Maselli:2023khq}. Gossan \emph{et al.}~\cite{Gossan:2011ha} give the distribution of the ringdown SNR over random sky positions, inclinations and polarization angles for a fixed source, and Ota and Chirenti~\cite{Ota:2019bzl} weight the inclinations analytically, but we are not aware of a study of how ringdown measurement errors are distributed over orientations. For the SNR alone this distribution is classic~\cite{Finn:1992xs,Chen:2017wpg}, and Schutz~\cite{Schutz:2011tw} derived the distribution of the inclinations of detected events, which favors face-on systems.

\subsection{Marginalization and link to the deformation coefficients}

Each of the Fisher matrices constructed has size $16 \times 16$, since the free parameters of~\eqref{eq:fit-modes} are the amplitudes, frequencies, damping times and phases of all four fitted modes. However, we have no prior information about the amplitudes and phases, contrary to the frequencies and damping times, which should be close to Kerr values. Therefore, we marginalize over all amplitudes and phases by taking the Schur complement of each Fisher matrix. Write one Fisher matrix in block form, separating the parameters $\vartheta$ into those of interest and the nuisance parameters over which we want to marginalize. In the present case, the parameters of interest are the frequencies and damping times, which we write as the real and imaginary parts $(\omega_R,\omega_I)$ of the complex frequencies, to match the rows of the Jacobian below:
\begin{equation}
    \bm{\omega} = \begin{pmatrix} \omega_{R,220} & \omega_{I,220} & \cdots & \omega_{R,440} & \omega_{I,440} \end{pmatrix}\,,
\end{equation}
while the nuisance parameters are the amplitudes and phases:
\begin{equation}
    \bm{\eta} = \begin{pmatrix} \mathcal{A}_{220} & \phi_{220} & \cdots & \mathcal{A}_{440} & \phi_{440} \end{pmatrix}\,.
\end{equation}
The Fisher matrix in its block form is then
\begin{equation}
    \Gamma = \begin{pmatrix}
        \Gamma_{\bm{\omega}\bm{\omega}} & \Gamma_{\bm{\omega}\bm{\eta}} \\
        \Gamma_{\bm{\eta}\bm{\omega}} & \Gamma_{\bm{\eta}\bm{\eta}}
    \end{pmatrix} \,.
\end{equation}
Then, the new Fisher matrix obtained after marginalizing is
\begin{equation}
    I_{\bm{\omega}} = \Gamma_{\bm{\omega}\bm{\omega}} - \Gamma_{\bm{\omega}\bm{\eta}} \Gamma^{-1}_{\bm{\eta}\bm{\eta}} \Gamma_{\bm{\eta}\bm{\omega}} \,.
\end{equation}
This matrix has size $8\times8$ only. It can now be linked to the deformation coefficients introduced in Sec.~\ref{sec:QNM-spectrum}.

The fit~\eqref{eq:fit-modes} measures the complex frequencies $\bm{\omega}$. In the deformed theory these four frequencies are not independent, as they are fixed by the remnant mass and spin and by the deformation coefficients $\bm{\theta}$. We obtain the information on $\bm{\theta}$ in two steps: a change of variables from the frequencies to $\bm{\vartheta}=(\bm{\theta},M_f,\chi_f)$, followed by a marginalization over the mass and spin of the remnant.

Around the injected signal ($\bm{\theta}=0$ and the GR values of $M_f$ and $\chi_f$), a small change of the parameters shifts the frequencies by $\delta\bm{\omega}=K\,\delta\bm{\vartheta}$, with $K$ the Jacobian matrix
\begin{equation}
    K=\begin{pmatrix}
        \partial_{p_0}\omega_{220} & \cdots & \partial_{q_{M_\text{max}}}\omega_{220} & \partial_{M_f}\omega_{220} & \partial_{\chi_f}\omega_{220}\\
        \vdots & & \vdots & \vdots & \vdots\\
        \partial_{p_0}\omega_{440} & \cdots & \partial_{q_{M_\text{max}}}\omega_{440} & \partial_{M_f}\omega_{440} & \partial_{\chi_f}\omega_{440}
    \end{pmatrix}
    =\begin{pmatrix} J & L\end{pmatrix},
    \qquad
    L=\Big(-\frac{\bm{\omega}}{M_f}\ \Big|\ \partial_{\chi_f}\bm{\omega}\Big).
    \label{eq:K}
\end{equation}
Each row is complex and stands for two real rows, its real and imaginary parts, so $K$ is a real $8\times(N_{\bm{\theta}}+2)$ matrix, with $N_{\bm{\theta}}=N_\text{max}+M_\text{max}+2$ the number of deformation coefficients.
\begin{itemize}
    \item The block $J=\partial\bm{\omega}/\partial\bm{\theta}$, evaluated at $\bm{\theta}=0$, contains the sensitivity coefficients of Sec.~\ref{sec:sensitivity-coeffs}.
    \item The mass column is exact: the mass is the only scale of the problem, so $M_f\,\omega$ depends only on $\chi_f$ and $\bm{\theta}$, which gives $\partial_{M_f}\bm{\omega}=-\bm{\omega}/M_f$.
    \item The spin column is the derivative of the Kerr spectrum.
\end{itemize}
By the chain rule, the Fisher matrix of $\bm{\vartheta}$ is
\begin{equation}
    F=K^{\rm T} I_\omega K=
    \begin{pmatrix}
        J^{\rm T} I_\omega J & J^{\rm T} I_\omega L\\
        L^{\rm T} I_\omega J & L^{\rm T} I_\omega L
    \end{pmatrix}.
    \label{eq:Fblock}
\end{equation}
The upper-left block $J^{\rm T}I_\omega J$ is the information on $\bm{\theta}$ when the mass and spin are known. The off-diagonal blocks measure how far a deformation can be imitated by a change of the mass and spin.

Without prior information on $M_f$ and $\chi_f$, they are fitted jointly with the deformation from all four modes, and we marginalize over them by taking the Schur complement of the mass-spin block of~\eqref{eq:Fblock}:
\begin{equation}
    F_{\bm{\theta}} = J^{\rm T} I_\omega J - J^{\rm T} I_\omega L\big(L^{\rm T} I_\omega L\big)^{-1} L^{\rm T} I_\omega J = J^{\rm T}\Big[I_\omega - I_\omega L\big(L^{\rm T} I_\omega L\big)^{-1} L^{\rm T} I_\omega\Big] J\,.
    \label{eq:Ftheta}
\end{equation}
For each deformation, the mass and spin are re-fitted to absorb as much of its frequency shifts as they can, in the least-squares sense weighted by $I_\omega$, and only what remains informs $\bm{\theta}$.

Once the constraints~\eqref{eq:zero-sum} are imposed, $\bm\theta$ has $N_{\bm\theta}-2$ independent components, and those not constrained by $F_{\bm\theta}$ are set by the prior of Sec.~\ref{sec:prior-chebyshev}. Since this prior does not involve $M_f$ and $\chi_f$, it can be added either before or after the marginalization, with the same result.

\section{Prior on the deformation coefficients}

\subsection{Prior conditioned on the constraints}
\label{app:prior-conditioned}

The prior of Sec.~\ref{sec:prior-chebyshev} first treats the Chebyshev coefficients as independent Gaussian variables. Imposing the constraints~\eqref{eq:zero-sum} amounts to conditioning this Gaussian on the sum of the coefficients being zero. The result is again a Gaussian, now restricted to the hyperplane where this sum vanishes, with the covariance
\begin{equation}
    \Sigma^{(0)}_{ij} = s_i^2\,\delta_{ij} - \frac{s_i^2s_j^2}{\sum_k s_k^2} \,.
    \label{eq:prior-conditioned}
\end{equation}
Intuitively, conditioning removes the sum of the coefficients from each of them in proportion to its prior variance. The plateau coefficients, which have the largest variances, absorb most of this correction and become anticorrelated. The coefficients of the geometric tail are left nearly unchanged, so that the shape of the prior described in Sec.~\ref{sec:prior-chebyshev} is preserved. The same construction applies to the $q_i$, and the two sequences remain independent, so that $\Sigma_p=\mathrm{diag}(\Sigma^{(0)},\Sigma^{(1)})$.

\subsection{Normalization constants of the prior}
\label{app:normalization-constants}

To fix the normalization constants $\mathcal N_0$ and $\mathcal N_1$ introduced in Sec.~\ref{sec:prior-chebyshev}, we consider the relative deformations $h_0(r)$ and $h_1(r)$ of $W_0$ and $\tilde W_1$ in~\eqref{eq:decomposition-h0-h1}. Under the prior, they are independent Gaussian random functions with zero mean. At a given radius, $h_0(r)$ is a sum of correlated Gaussian variables, so its variance is
\begin{equation}
    \operatorname{Var}\big[h_0(r)\big]=\mathbf E\big[h_0(r)^2\big]=\sum_{i,j} \Sigma^{(0)}_{ij}\,T_i\!\left(1-\frac{2}{r}\right)T_j\!\left(1-\frac{2}{r}\right)\,,
\end{equation}
and likewise for $h_1$ with $\Sigma^{(1)}$. This variance depends on $r$: for instance, it vanishes at infinity, where the constraints~\eqref{eq:zero-sum} impose $h_0=h_1=0$. Our goal is to define the size of the deformation by a single number $\varepsilon$, independently of $r$ and of the number of terms in the truncated series. To this end, we measure the change of the objects that are deformed, namely $W_0$ and $\tilde W_1$, in the coordinate $r_{*,0}$ of the wave equation.

Concretely, we measure the change $\delta W_0=W_0h_0$ of the superpotential by its norm relative to $W_0$, in $L^2$ over the tortoise coordinate from the horizon ($r_{*,0}\to-\infty$) to infinity ($r_{*,0}\to+\infty$), taken at zeroth order in spin, $\mathrm dr_{*,0}=\mathrm dr/f_0$. We then define $\varepsilon$ as the typical value of this ratio:
\begin{equation}
    \varepsilon^2=\frac{\int_{-\infty}^{+\infty}\mathbf E\big[(W_0h_0)^2\big]\,\mathrm dr_{*,0}}{\int_{-\infty}^{+\infty}(W_0)^2\,\mathrm dr_{*,0}}
    =\frac{\int_{-\infty}^{+\infty}(W_0)^2\operatorname{Var}[h_0]\,\mathrm dr_{*,0}}{\int_{-\infty}^{+\infty}(W_0)^2\,\mathrm dr_{*,0}} \,.
    \label{eq:prior-normalization}
\end{equation}
This is the variance of $h_0$ averaged over the exterior with the weight\footnote{Other weights (the potential, $W_0\,\mathrm dr_{*,0}$, uniform in $M/r$, or the Chebyshev weight) only rescale $\varepsilon$, by at most $10\%$, and leave the shape of the prior and the measured directions unchanged.} $(W_0)^2$. Expanding $h_0$, the norm of a given deformation is a double sum $\sum_{i,j}G^{(0)}_{ij}\,p_ip_j$, with
\begin{equation}
    G^{(0)}_{ij}=\frac{\int(W_0)^2\,T_iT_j\,\mathrm dr_{*,0}}{\int(W_0)^2\,\mathrm dr_{*,0}} \,.
\end{equation}
Taking the expectation over the prior, which has zero mean, gives
\begin{equation}
    \varepsilon^2= \sum_{i,j}G^{(0)}_{ij}\,\Sigma^{(0)}_{ij} \,.
    \label{eq:prior-diagonal}
\end{equation}
Since the constraints~\eqref{eq:zero-sum} correlate the coefficients, the off-diagonal terms contribute. We proceed likewise for $h_1$ with $\tilde W_1$, $\Sigma^{(1)}$ and $G^{(1)}_{ij}$. The conditioned covariance~\eqref{eq:prior-conditioned} is proportional to the overall scale of the widths $s_i$, so that $\Sigma^{(0)}=\varepsilon^2\mathcal N_0^2\hat\Sigma$, where $\hat\Sigma$ is given by~\eqref{eq:prior-conditioned} with $s_i$ replaced by $\hat s_i$. Inserting this into~\eqref{eq:prior-diagonal} fixes the constants:
\begin{equation}
    \mathcal N_0^{-2}=\sum_{i,j}G^{(0)}_{ij}\,\hat\Sigma_{ij}\,,\qquad
    \mathcal N_1^{-2}=\sum_{i,j}G^{(1)}_{ij}\,\hat\Sigma_{ij}\,.
\end{equation}
The sums run over the untruncated series, but given the geometric decay of $\hat s_i$, truncating them around $i=10$ changes nearly nothing. As the weights $W_0$ and $\tilde W_1$ depend on $\ell$, the choice of $\ell$ for the evaluation could play a role in the computation of the normalization constants. However, we find that evaluating them at $\ell=\{2, 3, 4\}$ changes their values by at most $0.5\%$.

In the case $i_p = 2$ and $\varrho = 6$, used throughout the rest of this work, we obtain 
\begin{equation}
    \mathcal N_0=0.773 \qq{and} \mathcal N_1=0.772 \,.
\end{equation}

\bibliographystyle{apsrev4-2-arxiv}
\bibliography{biblio}

@article{Sennett:2016klh,
    author = "Sennett, Noah and Marsat, Sylvain and Buonanno, Alessandra",
    title = "{Gravitational waveforms in scalar-tensor gravity at 2PN relative order}",
    eprint = "1607.01420",
    archivePrefix = "arXiv",
    primaryClass = "gr-qc",
    doi = "10.1103/PhysRevD.94.084003",
    journal = "Phys. Rev. D",
    volume = "94",
    number = "8",
    pages = "084003",
    year = "2016"
}

@article{Creci:2024wfu,
    author = "Creci, Gast{\'o}n and van Gemeren, Iris and Hinderer, Tanja and Steinhoff, Jan",
    title = "{Tidal effects in gravitational waves from neutron stars in scalar-tensor theories of gravity}",
    eprint = "2412.06620",
    archivePrefix = "arXiv",
    primaryClass = "gr-qc",
    doi = "10.21468/SciPostPhysCore.8.2.042",
    journal = "SciPost Phys. Core",
    volume = "8",
    pages = "042",
    year = "2025"
}

@article{vanGemeren:2023rhh,
    author = "van Gemeren, Iris and Shiralilou, Banafsheh and Hinderer, Tanja",
    title = "{Dipolar tidal effects in gravitational waves from scalarized black hole binary inspirals in quadratic gravity}",
    eprint = "2302.08480",
    archivePrefix = "arXiv",
    primaryClass = "gr-qc",
    doi = "10.1103/PhysRevD.108.024026",
    journal = "Phys. Rev. D",
    volume = "108",
    number = "2",
    pages = "024026",
    year = "2023",
    note = "[Erratum: Phys.Rev.D 109, 089901 (2024)]"
}

@article{Shiralilou:2021mfl,
    author = "Shiralilou, Banafsheh and Hinderer, Tanja and Nissanke, Samaya M. and Ortiz, N{\'e}stor and Witek, Helvi",
    title = "{Post-Newtonian gravitational and scalar waves in scalar-Gauss{\textendash}Bonnet gravity}",
    eprint = "2105.13972",
    archivePrefix = "arXiv",
    primaryClass = "gr-qc",
    doi = "10.1088/1361-6382/ac4196",
    journal = "Class. Quant. Grav.",
    volume = "39",
    number = "3",
    pages = "035002",
    year = "2022"
}

@article{Chung:2026nwo,
    author = "Chung, Adrian Ka-Wai and Dyer, Richard and Kinowski, Tomasz and Moore, Christopher J.",
    title = "{Black Hole Fine Structure}",
    eprint = "2610.18989",
    archivePrefix = "arXiv",
    primaryClass = "gr-qc",
    month = "10",
    year = "2026"
}

@article{LIGOScientific:2025wao,
    author = "Abac, A. G. and others",
    collaboration = "LIGO Scientific, Virgo, KAGRA",
    title = "{Black Hole Spectroscopy and Tests of General Relativity with GW250114}",
    eprint = "2509.08099",
    archivePrefix = "arXiv",
    primaryClass = "gr-qc",
    reportNumber = "LIGO P2500461",
    doi = "10.1103/6c61-fm1n",
    journal = "Phys. Rev. Lett.",
    volume = "136",
    number = "4",
    pages = "041403",
    year = "2026"
}

@article{LIGOScientific:2026oim,
    author = "Abac, A. G. and others",
    collaboration = "LIGO Scientific, VIRGO, KAGRA",
    title = "{GWTC-5.0: Tests of General Relativity}",
    eprint = "2607.19293",
    archivePrefix = "arXiv",
    primaryClass = "gr-qc",
    reportNumber = "LIGO-P2500781",
    month = "7",
    year = "2026"
}

@article{Schwarzschild1916,
	author  = {Schwarzschild, Karl},
	title   = {{\"U}ber das Gravitationsfeld eines Massenpunktes nach der Einsteinschen Theorie},
	journal = {Sitzungsberichte der K{\"o}niglich Preu{\ss}ischen Akademie der Wissenschaften zu Berlin},
	year    = {1916},
	pages   = {189--196},
	bibcode = {1916SPAW.......189S}
}

@article{Asuncion:2026efk,
    author = "Asuncion, Miguel Yulo and D'Addario, Giovanni and Sotiriou, Thomas P.",
    title = "{Beyond black hole spectroscopy: Quasinormal mode contamination by massless scalars}",
    eprint = "2607.08619",
    archivePrefix = "arXiv",
    primaryClass = "gr-qc",
    doi = "10.1103/s1c3-p83s",
    journal = "Phys. Rev. D",
    volume = "114",
    number = "12",
    pages = "124033",
    year = "2026"
}

@article{Lestingi:2025jyb,
    author = "Lestingi, Jacopo and D'Addario, Giovanni and Sotiriou, Thomas P.",
    title = "{Frequency contamination from new fundamental fields in black hole ringdowns}",
    eprint = "2505.18261",
    archivePrefix = "arXiv",
    primaryClass = "gr-qc",
    doi = "10.1103/vdk4-tg61",
    journal = "Phys. Rev. D",
    volume = "112",
    number = "6",
    pages = "064070",
    year = "2025"
}

@article{Gautschi1967,
	title = {Computational Aspects of Three-Term Recurrence Relations},
	volume = {9},
	ISSN = {1095-7200},
	url = {http://dx.doi.org/10.1137/1009002},
	DOI = {10.1137/1009002},
	number = {1},
	journal = {SIAM Review},
	publisher = {Society for Industrial & Applied Mathematics (SIAM)},
	author = {Gautschi,  Walter},
	year = {1967},
	month = Jan,
	pages = {24--82}
}

@book{Chandrasekhar1983,
	author    = {Chandrasekhar, Subrahmanyan},
	title     = {The Mathematical Theory of Black Holes},
	year      = {1983},
	publisher = {Clarendon Press},
	address   = {Oxford},
	series    = {International Series of Monographs on Physics},
	volume    = {69},
	isbn      = {9780198512912}
}

@techreport{ETO:GCR2026,
	author      = "{Einstein Telescope Organisation}",
	title       = "{Geometry Comparison Report: Executive Summary}",
	institution = "Einstein Telescope Organisation",
	number      = "EDMS 3529996",
	note        = "First release",
	month       = oct,
	year        = "2026",
	url         = "https://edms.cern.ch/document/3529996"
}

@misc{ET:curves2025,
	author       = "{ET Collaboration}",
	title        = "{ET sensitivity curves, 2025 baseline}",
	howpublished = "\url{https://gitlab.et-gw.eu/pub/et-sensitivity-curves}",
	note         = "Snapshot of January 2026",
	year         = "2026"
}

@article{Pacilio:2023mvk,
    author = "Pacilio, Costantino and Bhagwat, Swetha",
    title = "{Identifying modified theories of gravity using binary black-hole ringdowns}",
    eprint = "2301.02267",
    archivePrefix = "arXiv",
    primaryClass = "gr-qc",
    doi = "10.1103/PhysRevD.107.083021",
    journal = "Phys. Rev. D",
    volume = "107",
    number = "8",
    pages = "083021",
    year = "2023"
}

@article{Maenaut:2024oci,
    author = "Maenaut, Simon and Carullo, Gregorio and Cano, Pablo A. and Liu, Anna and Cardoso, Vitor and Hertog, Thomas and Li, Tjonnie G. F.",
    title = "{Ringdown analysis of rotating black holes in effective field theory extensions of general relativity}",
    eprint = "2411.17893",
    archivePrefix = "arXiv",
    primaryClass = "gr-qc",
    reportNumber = "LIGO-P2400551",
    doi = "10.1103/k3hv-cqfn",
    journal = "Phys. Rev. D",
    volume = "113",
    number = "4",
    pages = "044039",
    year = "2026"
}

@article{Maselli:2019mjd,
    author = "Maselli, Andrea and Pani, Paolo and Gualtieri, Leonardo and Berti, Emanuele",
    title = "{Parametrized ringdown spin expansion coefficients: a data-analysis framework for black-hole spectroscopy with multiple events}",
    eprint = "1910.12893",
    archivePrefix = "arXiv",
    primaryClass = "gr-qc",
    doi = "10.1103/PhysRevD.101.024043",
    journal = "Phys. Rev. D",
    volume = "101",
    number = "2",
    pages = "024043",
    year = "2020"
}

@article{Carullo:2021dui,
    author = "Carullo, Gregorio",
    title = "{Enhancing modified gravity detection from gravitational-wave observations using the parametrized ringdown spin expansion coeffcients formalism}",
    eprint = "2102.05939",
    archivePrefix = "arXiv",
    primaryClass = "gr-qc",
    doi = "10.1103/PhysRevD.103.124043",
    journal = "Phys. Rev. D",
    volume = "103",
    number = "12",
    pages = "124043",
    year = "2021"
}

@article{Volkel:2026qqz,
    author = {V{\"o}lkel, Sebastian H. and Franchini, Nicola},
    title = "{Constraining deviations from the Teukolsky equation with GW250114}",
    eprint = "2607.26561",
    archivePrefix = "arXiv",
    primaryClass = "gr-qc",
    doi = "10.1103/zzzw-vpgx",
    journal = "Phys. Rev. D",
    volume = "114",
    number = "10",
    pages = "104038",
    year = "2026"
}

@article{Huterer:2002hy,
    author = "Huterer, Dragan and Starkman, Glenn",
    title = "{Parameterization of dark-energy properties: A Principal-component approach}",
    eprint = "astro-ph/0207517",
    archivePrefix = "arXiv",
    reportNumber = "CWRU-07-02",
    doi = "10.1103/PhysRevLett.90.031301",
    journal = "Phys. Rev. Lett.",
    volume = "90",
    pages = "031301",
    year = "2003"
}

@article{Raveri:2018wln,
    author = "Raveri, Marco and Hu, Wayne",
    title = "{Concordance and Discordance in Cosmology}",
    eprint = "1806.04649",
    archivePrefix = "arXiv",
    primaryClass = "astro-ph.CO",
    doi = "10.1103/PhysRevD.99.043506",
    journal = "Phys. Rev. D",
    volume = "99",
    number = "4",
    pages = "043506",
    year = "2019"
}

@article{Pai:2012mv,
    author = "Pai, Archana and Arun, K. G.",
    title = "{Singular value decomposition in parametrised tests of post-Newtonian theory}",
    eprint = "1207.1943",
    archivePrefix = "arXiv",
    primaryClass = "gr-qc",
    reportNumber = "LIGO-DOCUMENT-P1200075",
    doi = "10.1088/0264-9381/30/2/025011",
    journal = "Class. Quant. Grav.",
    volume = "30",
    pages = "025011",
    year = "2013"
}

@article{Saleem:2021nsb,
    author = "Saleem, Muhammed and Datta, Sayantani and Arun, K. G. and Sathyaprakash, B. S.",
    title = "{Parametrized tests of post-Newtonian theory using principal component analysis}",
    eprint = "2110.10147",
    archivePrefix = "arXiv",
    primaryClass = "gr-qc",
    doi = "10.1103/PhysRevD.105.084062",
    journal = "Phys. Rev. D",
    volume = "105",
    number = "8",
    pages = "084062",
    year = "2022"
}

@article{Volkel:2022aca,
    author = {V{\"o}lkel, Sebastian H. and Franchini, Nicola and Barausse, Enrico},
    title = "{Theory-agnostic reconstruction of potential and couplings from quasinormal modes}",
    eprint = "2202.08655",
    archivePrefix = "arXiv",
    primaryClass = "gr-qc",
    doi = "10.1103/PhysRevD.105.084046",
    journal = "Phys. Rev. D",
    volume = "105",
    number = "8",
    pages = "084046",
    year = "2022"
}

@article{Regge:1957td,
    author = "Regge, Tullio and Wheeler, John A.",
    title = "{Stability of a Schwarzschild singularity}",
    doi = "10.1103/PhysRev.108.1063",
    journal = "Phys. Rev.",
    volume = "108",
    pages = "1063--1069",
    year = "1957"
}

@article{Zerilli:1970se,
    author = "Zerilli, Frank J.",
    title = "{Effective potential for even parity Regge-Wheeler gravitational perturbation equations}",
    doi = "10.1103/PhysRevLett.24.737",
    journal = "Phys. Rev. Lett.",
    volume = "24",
    pages = "737--738",
    year = "1970"
}

@article{Teukolsky:1972my,
    author = "Teukolsky, S. A.",
    title = "{Rotating black holes - separable wave equations for gravitational and electromagnetic perturbations}",
    reportNumber = "OAP-291",
    doi = "10.1103/PhysRevLett.29.1114",
    journal = "Phys. Rev. Lett.",
    volume = "29",
    pages = "1114--1118",
    year = "1972"
}

@article{Teukolsky:1973ha,
    author = "Teukolsky, Saul A.",
    title = "{Perturbations of a rotating black hole. 1. Fundamental equations for gravitational electromagnetic and neutrino field perturbations}",
    doi = "10.1086/152444",
    journal = "Astrophys. J.",
    volume = "185",
    pages = "635--647",
    year = "1973"
}

@article{Cano:2024wzo,
    author = "Cano, Pablo A. and David, Marina",
    title = "{Isospectrality in Effective Field Theory Extensions of General Relativity}",
    eprint = "2407.12080",
    archivePrefix = "arXiv",
    primaryClass = "hep-th",
    doi = "10.1103/PhysRevLett.134.191401",
    journal = "Phys. Rev. Lett.",
    volume = "134",
    number = "19",
    pages = "191401",
    year = "2025"
}

@article{Bah:2026aia,
    author = "Bah, Ibrahima and Berti, Emanuele and De Luca, Valerio and Ganchev, Bogdan and Pere{\~n}iguez, David",
    title = "{Gravitational electric-magnetic duality at the light ring and quasinormal mode isospectrality in effective field theories}",
    eprint = "2605.03018",
    archivePrefix = "arXiv",
    primaryClass = "gr-qc",
    month = "5",
    year = "2026"
}

@article{Silva:2026jih,
    author = "Silva, Hector O. and Tambalo, Giovanni and Glampedakis, Kostas and Yagi, Kent",
    title = "{Quasinormal modes and their excitation beyond general relativity. II. Isospectrality loss in gravitational waveforms}",
    eprint = "2601.13411",
    archivePrefix = "arXiv",
    primaryClass = "gr-qc",
    doi = "10.1103/lgfg-lvjn",
    journal = "Phys. Rev. D",
    volume = "113",
    number = "8",
    pages = "084012",
    year = "2026"
}

@article{Franchini:2023xhd,
    author = "Franchini, Nicola",
    title = "{Slow rotation black hole perturbation theory}",
    eprint = "2305.19313",
    archivePrefix = "arXiv",
    primaryClass = "gr-qc",
    doi = "10.1103/PhysRevD.108.044079",
    journal = "Phys. Rev. D",
    volume = "108",
    number = "4",
    pages = "044079",
    year = "2023"
}

@article{Cano:2024jkd,
    author = {Cano, Pablo A. and Capuano, Lodovico and Franchini, Nicola and Maenaut, Simon and V{\"o}lkel, Sebastian H.},
    title = "{Parametrized quasinormal mode framework for modified Teukolsky equations}",
    eprint = "2407.15947",
    archivePrefix = "arXiv",
    primaryClass = "gr-qc",
    doi = "10.1103/PhysRevD.110.104007",
    journal = "Phys. Rev. D",
    volume = "110",
    number = "10",
    pages = "104007",
    year = "2024",
    note = "[Erratum: Phys.Rev.D 113, 069902 (2026)]"
}

@article{Volkel:2022khh,
    author = {V{\"o}lkel, Sebastian H. and Franchini, Nicola and Barausse, Enrico and Berti, Emanuele},
    title = "{Constraining modifications of black hole perturbation potentials near the light ring with quasinormal modes}",
    eprint = "2209.10564",
    archivePrefix = "arXiv",
    primaryClass = "gr-qc",
    doi = "10.1103/PhysRevD.106.124036",
    journal = "Phys. Rev. D",
    volume = "106",
    number = "12",
    pages = "124036",
    year = "2022"
}

@article{Maselli:2023khq,
    author = "Maselli, Andrea and Yi, Sophia and Pierini, Lorenzo and Vellucci, Vania and Reali, Luca and Gualtieri, Leonardo and Berti, Emanuele",
    title = "{Black hole spectroscopy beyond Kerr: Agnostic and theory-based tests with next-generation interferometers}",
    eprint = "2311.14803",
    archivePrefix = "arXiv",
    primaryClass = "gr-qc",
    doi = "10.1103/PhysRevD.109.064060",
    journal = "Phys. Rev. D",
    volume = "109",
    number = "6",
    pages = "064060",
    year = "2024"
}

@article{Glampedakis:2017rar,
    author = "Glampedakis, Kostas and Johnson, Aaron D. and Kennefick, Daniel",
    title = "{Darboux transformation in black hole perturbation theory}",
    eprint = "1702.06459",
    archivePrefix = "arXiv",
    primaryClass = "gr-qc",
    doi = "10.1103/PhysRevD.96.024036",
    journal = "Phys. Rev. D",
    volume = "96",
    number = "2",
    pages = "024036",
    year = "2017"
}

@article{Cooper:1994eh,
    author = "Cooper, Fred and Khare, Avinash and Sukhatme, Uday",
    title = "{Supersymmetry and quantum mechanics}",
    eprint = "hep-th/9405029",
    archivePrefix = "arXiv",
    reportNumber = "LA-UR-94-569",
    doi = "10.1016/0370-1573(94)00080-M",
    journal = "Phys. Rept.",
    volume = "251",
    pages = "267--385",
    year = "1995"
}

@article{Chandrasekhar:1975nkd,
    author = "Chandrasekhar, Subrahmanyan",
    title = "{On the equations governing the perturbations of the Schwarzschild black hole}",
    doi = "10.1098/rspa.1975.0066",
    journal = "Proc. Roy. Soc. Lond. A",
    volume = "343",
    number = "1634",
    pages = "289--298",
    year = "1975"
}

@article{Chandrasekhar:1975zza,
    author = "Chandrasekhar, S. and Detweiler, Steven L.",
    title = "{The quasi-normal modes of the Schwarzschild black hole}",
    doi = "10.1098/rspa.1975.0112",
    journal = "Proc. Roy. Soc. Lond. A",
    volume = "344",
    pages = "441--452",
    year = "1975"
}

@article{Chandrasekhar:1984mgh,
    author = "Chandrasekhar, Subrahmanyan",
    title = "{On algebraically special perturbations of black holes}",
    doi = "10.1098/rspa.1984.0021",
    journal = "Proc. Roy. Soc. Lond. A",
    volume = "392",
    number = "1802",
    pages = "1--13",
    year = "1984"
}

@article{Berti:2009kk,
    author = "Berti, Emanuele and Cardoso, Vitor and Starinets, Andrei O.",
    title = "{Quasinormal modes of black holes and black branes}",
    eprint = "0905.2975",
    archivePrefix = "arXiv",
    primaryClass = "gr-qc",
    doi = "10.1088/0264-9381/26/16/163001",
    journal = "Class. Quant. Grav.",
    volume = "26",
    pages = "163001",
    year = "2009"
}

@article{Kerr:1963ud,
    author = "Kerr, Roy P.",
    title = "{Gravitational field of a spinning mass as an example of algebraically special metrics}",
    doi = "10.1103/PhysRevLett.11.237",
    journal = "Phys. Rev. Lett.",
    volume = "11",
    pages = "237--238",
    year = "1963"
}

@article{Chrzanowski:1975wv,
    author = "Chrzanowski, P. L.",
    title = "{Vector Potential and Metric Perturbations of a Rotating Black Hole}",
    doi = "10.1103/PhysRevD.11.2042",
    journal = "Phys. Rev. D",
    volume = "11",
    pages = "2042--2062",
    year = "1975"
}

@article{Kegeles:1979an,
    author = "Kegeles, L. S. and Cohen, J. M.",
    title = "{CONSTRUCTIVE PROCEDURE FOR PERTURBATIONS OF SPACE-TIMES}",
    doi = "10.1103/PhysRevD.19.1641",
    journal = "Phys. Rev. D",
    volume = "19",
    pages = "1641--1664",
    year = "1979"
}

@article{Green:2019nam,
    author = "Green, Stephen R. and Hollands, Stefan and Zimmerman, Peter",
    title = "{Teukolsky formalism for nonlinear Kerr perturbations}",
    eprint = "1908.09095",
    archivePrefix = "arXiv",
    primaryClass = "gr-qc",
    doi = "10.1088/1361-6382/ab7075",
    journal = "Class. Quant. Grav.",
    volume = "37",
    number = "7",
    pages = "075001",
    year = "2020"
}

@article{Chandrasekhar:1976zz,
    author = "Chandrasekhar, S. and Detweiler, Steven L.",
    title = "{Equations governing gravitational perturbations of the Kerr black-hol e}",
    doi = "10.1098/rspa.1976.0101",
    journal = "Proc. Roy. Soc. Lond. A",
    volume = "350",
    pages = "165--174",
    year = "1976"
}

@article{Blazquez-Salcedo:2016enn,
    author = "Bl{\'a}zquez-Salcedo, Jose Luis and Macedo, Caio F. B. and Cardoso, Vitor and Ferrari, Valeria and Gualtieri, Leonardo and Khoo, Fech Scen and Kunz, Jutta and Pani, Paolo",
    title = "{Perturbed black holes in Einstein-dilaton-Gauss-Bonnet gravity: Stability, ringdown, and gravitational-wave emission}",
    eprint = "1609.01286",
    archivePrefix = "arXiv",
    primaryClass = "gr-qc",
    doi = "10.1103/PhysRevD.94.104024",
    journal = "Phys. Rev. D",
    volume = "94",
    number = "10",
    pages = "104024",
    year = "2016"
}

@article{Cardoso:2019mqo,
    author = "Cardoso, Vitor and Kimura, Masashi and Maselli, Andrea and Berti, Emanuele and Macedo, Caio F. B. and McManus, Ryan",
    title = "{Parametrized black hole quasinormal ringdown: Decoupled equations for nonrotating black holes}",
    eprint = "1901.01265",
    archivePrefix = "arXiv",
    primaryClass = "gr-qc",
    doi = "10.1103/PhysRevD.99.104077",
    journal = "Phys. Rev. D",
    volume = "99",
    number = "10",
    pages = "104077",
    year = "2019"
}

@article{Zhang:2026vgd,
    author = "Zhang, Zhen-Xiao and Lan, Chen and Miao, Yan-Gang",
    title = "{Darboux Isospectrality Constraints on Quasinormal Modes Deformed by Bumps}",
    eprint = "2609.07323",
    archivePrefix = "arXiv",
    primaryClass = "gr-qc",
    month = "9",
    year = "2026"
}

@article{Hatsuda:2020egs,
    author = "Hatsuda, Yasuyuki and Kimura, Masashi",
    title = "{Semi-analytic expressions for quasinormal modes of slowly rotating Kerr black holes}",
    eprint = "2006.15496",
    archivePrefix = "arXiv",
    primaryClass = "gr-qc",
    reportNumber = "RUP-20-23",
    doi = "10.1103/PhysRevD.102.044032",
    journal = "Phys. Rev. D",
    volume = "102",
    number = "4",
    pages = "044032",
    year = "2020"
}

@article{Yu:2025wpb,
    author = "Yu, Zhe and Wu, Liang-Bi",
    title = "{The parameterized quasinormal modes for modified Teukolsky equations}",
    eprint = "2511.02274",
    archivePrefix = "arXiv",
    primaryClass = "gr-qc",
    month = "11",
    year = "2025"
}

@article{Langlois:2022eta,
    author = "Langlois, David and Noui, Karim and Roussille, Hugo",
    title = "{Linear perturbations of Einstein-Gauss-Bonnet black holes}",
    eprint = "2204.04107",
    archivePrefix = "arXiv",
    primaryClass = "gr-qc",
    doi = "10.1088/1475-7516/2022/09/019",
    journal = "JCAP",
    volume = "09",
    pages = "019",
    year = "2022"
}

@article{McManus:2019ulj,
    author = "McManus, Ryan and Berti, Emanuele and Macedo, Caio F. B. and Kimura, Masashi and Maselli, Andrea and Cardoso, Vitor",
    title = "{Parametrized black hole quasinormal ringdown. II. Coupled equations and quadratic corrections for nonrotating black holes}",
    eprint = "1906.05155",
    archivePrefix = "arXiv",
    primaryClass = "gr-qc",
    doi = "10.1103/PhysRevD.100.044061",
    journal = "Phys. Rev. D",
    volume = "100",
    number = "4",
    pages = "044061",
    year = "2019"
}

@article{Grandclement:2007sb,
    author = "Grandclement, Philippe and Novak, Jerome",
    title = "{Spectral methods for numerical relativity}",
    eprint = "0706.2286",
    archivePrefix = "arXiv",
    primaryClass = "gr-qc",
    doi = "10.12942/lrr-2009-1",
    journal = "Living Rev. Rel.",
    volume = "12",
    pages = "1",
    year = "2009"
}

@article{Leaver:1985ax,
    author = "Leaver, E. W.",
    title = "{An Analytic representation for the quasi normal modes of Kerr black holes}",
    doi = "10.1098/rspa.1985.0119",
    journal = "Proc. Roy. Soc. Lond. A",
    volume = "402",
    pages = "285--298",
    year = "1985"
}

@article{Nollert:1999ji,
    author = "Nollert, Hans-Peter",
    title = "{TOPICAL REVIEW: Quasinormal modes: the characteristic `sound' of black holes and neutron stars}",
    doi = "10.1088/0264-9381/16/12/201",
    journal = "Class. Quant. Grav.",
    volume = "16",
    pages = "R159--R216",
    year = "1999"
}

@article{Schutz:1985km,
    author = "Schutz, Bernard F. and Will, Clifford M.",
    title = "{BLACK HOLE NORMAL MODES: A SEMIANALYTIC APPROACH}",
    reportNumber = "PRINT-85-0063 (WASH.U.,ST.LOUIS)",
    doi = "10.1086/184453",
    journal = "Astrophys. J. Lett.",
    volume = "291",
    pages = "L33--L36",
    year = "1985"
}

@article{Iyer:1986np,
    author = "Iyer, Sai and Will, Clifford M.",
    title = "{Black Hole Normal Modes: A {WKB} Approach. 1. Foundations and Application of a Higher Order {WKB} Analysis of Potential Barrier Scattering}",
    reportNumber = "Print-86-1482 (WASH. U., ST. LOUIS)",
    doi = "10.1103/PhysRevD.35.3621",
    journal = "Phys. Rev. D",
    volume = "35",
    pages = "3621",
    year = "1987"
}

@article{Konoplya:2003ii,
    author = "Konoplya, R. A.",
    title = "{Quasinormal behavior of the d-dimensional Schwarzschild black hole and higher order WKB approach}",
    eprint = "gr-qc/0303052",
    archivePrefix = "arXiv",
    doi = "10.1103/PhysRevD.68.024018",
    journal = "Phys. Rev. D",
    volume = "68",
    pages = "024018",
    year = "2003"
}

@article{Hirano:2024fgp,
    author = "Hirano, Shin'ichi and Kimura, Masashi and Yamaguchi, Masahide and Zhang, Jiale",
    title = "{Parametrized black hole quasinormal ringdown formalism for higher overtones}",
    eprint = "2404.09672",
    archivePrefix = "arXiv",
    primaryClass = "gr-qc",
    reportNumber = "RUP-24-6",
    doi = "10.1103/PhysRevD.110.024015",
    journal = "Phys. Rev. D",
    volume = "110",
    number = "2",
    pages = "024015",
    year = "2024"
}

@article{Hussain:2022ins,
    author = "Hussain, Asad and Zimmerman, Aaron",
    title = "{Approach to computing spectral shifts for black holes beyond Kerr}",
    eprint = "2206.10653",
    archivePrefix = "arXiv",
    primaryClass = "gr-qc",
    doi = "10.1103/PhysRevD.106.104018",
    journal = "Phys. Rev. D",
    volume = "106",
    number = "10",
    pages = "104018",
    year = "2022"
}

@article{Thomopoulos:2025nuf,
    author = {Thomopoulos, Spyros and V{\"o}lkel, Sebastian H. and Pfeiffer, Harald P.},
    title = "{Ringdown spectroscopy of phenomenologically modified black holes}",
    eprint = "2504.17848",
    archivePrefix = "arXiv",
    primaryClass = "gr-qc",
    doi = "10.1103/xtzl-lyn6",
    journal = "Phys. Rev. D",
    volume = "112",
    number = "6",
    pages = "064054",
    year = "2025"
}

@article{Gossan:2011ha,
    author = "Gossan, S. and Veitch, J. and Sathyaprakash, B. S.",
    title = "{Bayesian model selection for testing the no-hair theorem with black hole ringdowns}",
    eprint = "1111.5819",
    archivePrefix = "arXiv",
    primaryClass = "gr-qc",
    doi = "10.1103/PhysRevD.85.124056",
    journal = "Phys. Rev. D",
    volume = "85",
    pages = "124056",
    year = "2012"
}

@article{Meidam:2014jpa,
    author = "Meidam, J. and Agathos, M. and Van Den Broeck, C. and Veitch, J. and Sathyaprakash, B. S.",
    title = "{Testing the no-hair theorem with black hole ringdowns using TIGER}",
    eprint = "1406.3201",
    archivePrefix = "arXiv",
    primaryClass = "gr-qc",
    doi = "10.1103/PhysRevD.90.064009",
    journal = "Phys. Rev. D",
    volume = "90",
    number = "6",
    pages = "064009",
    year = "2014"
}

@article{Carullo:2018sfu,
    author = "Carullo, Gregorio and others",
    title = "{Empirical tests of the black hole no-hair conjecture using gravitational-wave observations}",
    eprint = "1805.04760",
    archivePrefix = "arXiv",
    primaryClass = "gr-qc",
    doi = "10.1103/PhysRevD.98.104020",
    journal = "Phys. Rev. D",
    volume = "98",
    number = "10",
    pages = "104020",
    year = "2018"
}

@article{Jaramillo:2020tuu,
    author = "Jaramillo, Jos{\'e} Luis and Panosso Macedo, Rodrigo and Al Sheikh, Lamis",
    title = "{Pseudospectrum and Black Hole Quasinormal Mode Instability}",
    eprint = "2004.06434",
    archivePrefix = "arXiv",
    primaryClass = "gr-qc",
    doi = "10.1103/PhysRevX.11.031003",
    journal = "Phys. Rev. X",
    volume = "11",
    number = "3",
    pages = "031003",
    year = "2021"
}

@article{Cheung:2021bol,
    author = "Cheung, Mark Ho-Yeuk and Destounis, Kyriakos and Macedo, Rodrigo Panosso and Berti, Emanuele and Cardoso, Vitor",
    title = "{Destabilizing the Fundamental Mode of Black Holes: The Elephant and the Flea}",
    eprint = "2111.05415",
    archivePrefix = "arXiv",
    primaryClass = "gr-qc",
    doi = "10.1103/PhysRevLett.128.111103",
    journal = "Phys. Rev. Lett.",
    volume = "128",
    number = "11",
    pages = "111103",
    year = "2022"
}

@article{ET:2019dnz,
    author = "Maggiore, Michele and others",
    collaboration = "ET",
    title = "{Science Case for the Einstein Telescope}",
    eprint = "1912.02622",
    archivePrefix = "arXiv",
    primaryClass = "astro-ph.CO",
    doi = "10.1088/1475-7516/2020/03/050",
    journal = "JCAP",
    volume = "03",
    pages = "050",
    year = "2020"
}

@article{Branchesi:2023mws,
    author = "Branchesi, Marica and others",
    title = "{Science with the Einstein Telescope: a comparison of different designs}",
    eprint = "2303.15923",
    archivePrefix = "arXiv",
    primaryClass = "gr-qc",
    reportNumber = "ET-0084A-23",
    doi = "10.1088/1475-7516/2023/07/068",
    journal = "JCAP",
    volume = "07",
    pages = "068",
    year = "2023"
}

@article{ET:2025xjr,
    author = "Abac, Adrian and others",
    collaboration = "ET",
    title = "{The Science of the Einstein Telescope}",
    eprint = "2503.12263",
    archivePrefix = "arXiv",
    primaryClass = "gr-qc",
    reportNumber = "ET-0036C-25",
    doi = "10.1088/1475-7516/2026/03/081",
    journal = "JCAP",
    volume = "03",
    pages = "081",
    year = "2026"
}

@article{Dreyer:2003bv,
    author = "Dreyer, Olaf and Kelly, Bernard J. and Krishnan, Badri and Finn, Lee Samuel and Garrison, David and Lopez-Aleman, Ramon",
    title = "{Black hole spectroscopy: Testing general relativity through gravitational wave observations}",
    eprint = "gr-qc/0309007",
    archivePrefix = "arXiv",
    doi = "10.1088/0264-9381/21/4/003",
    journal = "Class. Quant. Grav.",
    volume = "21",
    pages = "787--804",
    year = "2004"
}

@article{Berti:2005ys,
    author = "Berti, Emanuele and Cardoso, Vitor and Will, Clifford M.",
    title = "{On gravitational-wave spectroscopy of massive black holes with the space interferometer LISA}",
    eprint = "gr-qc/0512160",
    archivePrefix = "arXiv",
    doi = "10.1103/PhysRevD.73.064030",
    journal = "Phys. Rev. D",
    volume = "73",
    pages = "064030",
    year = "2006"
}

@article{Berti:2016lat,
    author = "Berti, Emanuele and Sesana, Alberto and Barausse, Enrico and Cardoso, Vitor and Belczynski, Krzysztof",
    title = "{Spectroscopy of Kerr black holes with Earth- and space-based interferometers}",
    eprint = "1605.09286",
    archivePrefix = "arXiv",
    primaryClass = "gr-qc",
    doi = "10.1103/PhysRevLett.117.101102",
    journal = "Phys. Rev. Lett.",
    volume = "117",
    number = "10",
    pages = "101102",
    year = "2016"
}

@article{Berti:2018vdi,
    author = "Berti, Emanuele and Yagi, Kent and Yang, Huan and Yunes, Nicol{\'a}s",
    title = "{Extreme Gravity Tests with Gravitational Waves from Compact Binary Coalescences: (II) Ringdown}",
    eprint = "1801.03587",
    archivePrefix = "arXiv",
    primaryClass = "gr-qc",
    doi = "10.1007/s10714-018-2372-6",
    journal = "Gen. Rel. Grav.",
    volume = "50",
    number = "5",
    pages = "49",
    year = "2018"
}

@article{Bhagwat:2023jwv,
    author = "Bhagwat, Swetha and Pacilio, Costantino and Pani, Paolo and Mapelli, Michela",
    title = "{Landscape of stellar-mass black-hole spectroscopy with third-generation gravitational-wave detectors}",
    eprint = "2304.02283",
    archivePrefix = "arXiv",
    primaryClass = "gr-qc",
    reportNumber = "ET-0106A-23",
    doi = "10.1103/PhysRevD.108.043019",
    journal = "Phys. Rev. D",
    volume = "108",
    number = "4",
    pages = "043019",
    year = "2023"
}

@article{Berti:2025hly,
    author = "Berti, Emanuele and others",
    editor = "Berti, Emanuele and Cardoso, Vitor and Carullo, Gregorio",
    title = "{Black hole spectroscopy: from theory to experiment}",
    eprint = "2505.23895",
    archivePrefix = "arXiv",
    primaryClass = "gr-qc",
    reportNumber = "RUP-25-10; YITP-25-64; RIKEN-iTHEMS-Report-25",
    doi = "10.1088/1361-6382/ae59e2",
    journal = "Class. Quant. Grav.",
    volume = "43",
    number = "12",
    pages = "123001",
    year = "2026"
}

@article{KAGRA:2021duu,
    author = "Abbott, R. and others",
    collaboration = "KAGRA, VIRGO, LIGO Scientific",
    title = "{Population of Merging Compact Binaries Inferred Using Gravitational Waves through GWTC-3}",
    eprint = "2111.03634",
    archivePrefix = "arXiv",
    primaryClass = "astro-ph.HE",
    reportNumber = "LIGO-P2100239 ; Data release: https://zenodo.org/record/5655785, LIGO-P2100239",
    doi = "10.1103/PhysRevX.13.011048",
    journal = "Phys. Rev. X",
    volume = "13",
    number = "1",
    pages = "011048",
    year = "2023"
}

@article{Hofmann:2016yih,
    author = "Hofmann, Fabian and Barausse, Enrico and Rezzolla, Luciano",
    title = "{The final spin from binary black holes in quasi-circular orbits}",
    eprint = "1605.01938",
    archivePrefix = "arXiv",
    primaryClass = "gr-qc",
    doi = "10.3847/2041-8205/825/2/L19",
    journal = "Astrophys. J. Lett.",
    volume = "825",
    number = "2",
    pages = "L19",
    year = "2016"
}

@article{Kamaretsos:2011um,
    author = "Kamaretsos, Ioannis and Hannam, Mark and Husa, Sascha and Sathyaprakash, B. S.",
    title = "{Black-hole hair loss: learning about binary progenitors from ringdown signals}",
    eprint = "1107.0854",
    archivePrefix = "arXiv",
    primaryClass = "gr-qc",
    doi = "10.1103/PhysRevD.85.024018",
    journal = "Phys. Rev. D",
    volume = "85",
    pages = "024018",
    year = "2012"
}

@article{London:2014cma,
    author = "London, Lionel and Shoemaker, Deirdre and Healy, James",
    title = "{Modeling ringdown: Beyond the fundamental quasinormal modes}",
    eprint = "1404.3197",
    archivePrefix = "arXiv",
    primaryClass = "gr-qc",
    doi = "10.1103/PhysRevD.90.124032",
    journal = "Phys. Rev. D",
    volume = "90",
    number = "12",
    pages = "124032",
    year = "2014",
    note = "[Erratum: Phys.Rev.D 94, 069902 (2016)]"
}

@article{Rezzolla:2007rz,
    author = "Rezzolla, Luciano and Barausse, Enrico and Dorband, Ernst Nils and Pollney, Denis and Reisswig, Christian and Seiler, Jennifer and Husa, Sascha",
    title = "{On the final spin from the coalescence of two black holes}",
    eprint = "0712.3541",
    archivePrefix = "arXiv",
    primaryClass = "gr-qc",
    doi = "10.1103/PhysRevD.78.044002",
    journal = "Phys. Rev. D",
    volume = "78",
    pages = "044002",
    year = "2008"
}

@article{Isi:2019aib,
    author = "Isi, Maximiliano and Giesler, Matthew and Farr, Will M. and Scheel, Mark A. and Teukolsky, Saul A.",
    title = "{Testing the no-hair theorem with GW150914}",
    eprint = "1905.00869",
    archivePrefix = "arXiv",
    primaryClass = "gr-qc",
    reportNumber = "LIGO-P1900135",
    doi = "10.1103/PhysRevLett.123.111102",
    journal = "Phys. Rev. Lett.",
    volume = "123",
    number = "11",
    pages = "111102",
    year = "2019"
}

@article{LIGOScientific:2021sio,
    author = "Abbott, R. and others",
    collaboration = "LIGO Scientific, VIRGO, KAGRA",
    title = "{Tests of General Relativity with GWTC-3}",
    eprint = "2112.06861",
    archivePrefix = "arXiv",
    primaryClass = "gr-qc",
    reportNumber = "LIGO-P2100275",
    doi = "10.1103/PhysRevD.112.084080",
    journal = "Phys. Rev. D",
    volume = "112",
    number = "8",
    pages = "084080",
    year = "2025"
}

@article{Finn:1992wt,
    author = "Finn, Lee S.",
    title = "{Detection, measurement and gravitational radiation}",
    eprint = "gr-qc/9209010",
    archivePrefix = "arXiv",
    reportNumber = "PRINT-93-0128 (NORTHWESTERN)",
    doi = "10.1103/PhysRevD.46.5236",
    journal = "Phys. Rev. D",
    volume = "46",
    pages = "5236--5249",
    year = "1992"
}

@article{Cutler:1994ys,
    author = "Cutler, Curt and Flanagan, Eanna E.",
    title = "{Gravitational waves from merging compact binaries: How accurately can one extract the binary's parameters from the inspiral wave form?}",
    eprint = "gr-qc/9402014",
    archivePrefix = "arXiv",
    reportNumber = "GRP-369",
    doi = "10.1103/PhysRevD.49.2658",
    journal = "Phys. Rev. D",
    volume = "49",
    pages = "2658--2697",
    year = "1994"
}

@article{Vallisneri:2007ev,
    author = "Vallisneri, Michele",
    title = "{Use and abuse of the Fisher information matrix in the assessment of gravitational-wave parameter-estimation prospects}",
    eprint = "gr-qc/0703086",
    archivePrefix = "arXiv",
    reportNumber = "LIGO-P070009-00-Z",
    doi = "10.1103/PhysRevD.77.042001",
    journal = "Phys. Rev. D",
    volume = "77",
    pages = "042001",
    year = "2008"
}

@article{Forteza:2022tgq,
    author = "Forteza, Xisco Jim{\'e}nez and Bhagwat, Swetha and Kumar, Sumit and Pani, Paolo",
    title = "{Novel Ringdown Amplitude-Phase Consistency Test}",
    eprint = "2205.14910",
    archivePrefix = "arXiv",
    primaryClass = "gr-qc",
    doi = "10.1103/PhysRevLett.130.021001",
    journal = "Phys. Rev. Lett.",
    volume = "130",
    number = "2",
    pages = "021001",
    year = "2023"
}

@article{Bhagwat:2019bwv,
    author = "Bhagwat, Swetha and Cabero, Miriam and Capano, Collin D. and Krishnan, Badri and Brown, Duncan A.",
    title = "{Detectability of the subdominant mode in a binary black hole ringdown}",
    eprint = "1910.13203",
    archivePrefix = "arXiv",
    primaryClass = "gr-qc",
    doi = "10.1103/PhysRevD.102.024023",
    journal = "Phys. Rev. D",
    volume = "102",
    number = "2",
    pages = "024023",
    year = "2020"
}

@article{Ota:2019bzl,
    author = "Ota, Iara and Chirenti, Cecilia",
    title = "{Overtones or higher harmonics? Prospects for testing the no-hair theorem with gravitational wave detections}",
    eprint = "1911.00440",
    archivePrefix = "arXiv",
    primaryClass = "gr-qc",
    doi = "10.1103/PhysRevD.101.104005",
    journal = "Phys. Rev. D",
    volume = "101",
    number = "10",
    pages = "104005",
    year = "2020"
}

@article{Finn:1992xs,
    author = "Finn, Lee Samuel and Chernoff, David F.",
    title = "{Observing binary inspiral in gravitational radiation: One interferometer}",
    eprint = "gr-qc/9301003",
    archivePrefix = "arXiv",
    reportNumber = "PRINT-93-0138 (NORTHWESTERN)",
    doi = "10.1103/PhysRevD.47.2198",
    journal = "Phys. Rev. D",
    volume = "47",
    pages = "2198--2219",
    year = "1993"
}

@article{Chen:2017wpg,
    author = "Chen, Hsin-Yu and Holz, Daniel E. and Miller, John and Evans, Matthew and Vitale, Salvatore and Creighton, Jolien",
    title = "{Distance measures in gravitational-wave astrophysics and cosmology}",
    eprint = "1709.08079",
    archivePrefix = "arXiv",
    primaryClass = "astro-ph.CO",
    doi = "10.1088/1361-6382/abd594",
    journal = "Class. Quant. Grav.",
    volume = "38",
    number = "5",
    pages = "055010",
    year = "2021"
}

@article{Schutz:2011tw,
    author = "Schutz, Bernard F.",
    title = "{Networks of gravitational wave detectors and three figures of merit}",
    eprint = "1102.5421",
    archivePrefix = "arXiv",
    primaryClass = "astro-ph.IM",
    reportNumber = "AEI-2011-008",
    doi = "10.1088/0264-9381/28/12/125023",
    journal = "Class. Quant. Grav.",
    volume = "28",
    pages = "125023",
    year = "2011"
}

@article{Bernard:2022noq,
    author = "Bernard, Laura and Blanchet, Luc and Trestini, David",
    title = "{Gravitational waves in scalar-tensor theory to one-and-a-half post-Newtonian order}",
    eprint = "2201.10924",
    archivePrefix = "arXiv",
    primaryClass = "gr-qc",
    doi = "10.1088/1475-7516/2022/08/008",
    journal = "JCAP",
    volume = "08",
    number = "08",
    pages = "008",
    year = "2022"
}

@article{Bernard:2023eul,
    author = "Bernard, Laura and Dones, Eve and Mougiakakos, Stavros",
    title = "{Tidal effects up to next-to-next-to-leading post-Newtonian order in massless scalar-tensor theories}",
    eprint = "2310.19679",
    archivePrefix = "arXiv",
    primaryClass = "gr-qc",
    doi = "10.1103/PhysRevD.109.044006",
    journal = "Phys. Rev. D",
    volume = "109",
    number = "4",
    pages = "044006",
    year = "2024"
}

@article{Julie:2024fwy,
    author = "Juli{\'e}, F{\'e}lix-Louis and Pompili, Lorenzo and Buonanno, Alessandra",
    title = "{Inspiral-merger-ringdown waveforms in Einstein-scalar-Gauss-Bonnet gravity within the effective-one-body formalism}",
    eprint = "2406.13654",
    archivePrefix = "arXiv",
    primaryClass = "gr-qc",
    doi = "10.1103/PhysRevD.111.024016",
    journal = "Phys. Rev. D",
    volume = "111",
    number = "2",
    pages = "024016",
    year = "2025"
}

@article{Dones:2025zbs,
    author = "Dones, Eve and Bernard, Laura",
    title = "{Tidal effects in the total flux and waveform in massless scalar-tensor theories to, respectively, relative 2PN and 1.5PN orders}",
    eprint = "2507.07676",
    archivePrefix = "arXiv",
    primaryClass = "gr-qc",
    doi = "10.1103/9j7m-xr4n",
    journal = "Phys. Rev. D",
    volume = "113",
    number = "8",
    pages = "084035",
    year = "2026"
}

@phdthesis{Dones:2025wvr,
    author = "Dones, Eve",
    title = "{Modelling strong field effects in gravitational waveforms from general relativity and alternative theories}",
    doi = "10.70675/b3d6922az9520z4992z979czcf6b4a9e2f97",
    school = "Universit{\'e} Paris Cit{\'e}",
    year = "2025"
}

\end{document}